\documentclass[aps,prd,10pt,twocolumn,superscriptaddress,nofootinbib,longbibliography,floatfix]{revtex4-2}
\usepackage[T1]{fontenc}
\usepackage{lmodern}
\usepackage{amsmath,amssymb,mathtools,bm}
\usepackage{graphicx}
\usepackage{booktabs,array,tabularx,multirow}
\usepackage[dvipsnames]{xcolor}
\usepackage{tikz}
\usetikzlibrary{arrows.meta,positioning,calc,backgrounds,patterns,fit}
\usepackage{hyperref}
\hypersetup{colorlinks=true,linkcolor=MidnightBlue,citecolor=MidnightBlue,urlcolor=MidnightBlue}
\usepackage{microtype}
\newcommand{\Ztwo}{\mathbb{Z}_2}
\newcommand{\Xt}{\widetilde X}
\newcommand{\Zt}{\widetilde Z}
\newcommand{\ket}[1]{\left|#1\right\rangle}

\newcommand{\avg}[1]{\left\langle #1\right\rangle}

\newcommand{\dt}{\Delta t}
\begin{document}

\hypersetup{
  pdftitle={Observing string breaking in an ancilla-free digital quantum simulation of (2+1)-dimensional Z2-Higgs gauge theory},
  pdfauthor={Somnath Roy, Md. Osama Ali, Rahul Dhungel, Ritajit Majumdar, Joana Fraxanet Morales, Pedro Rivero, Rudranil Basu, Indrakshi Raychowdhury, Enrique Rico}
}


\title{Observing string breaking in an ancilla-free digital quantum simulation of 
\texorpdfstring{$(2+1)$-dimensional $\mathbb Z_2$-Higgs}{(2+1)-dimensional Z2-Higgs} gauge theory }

\author{Somnath Roy}
\affiliation{Department of Physics, Birla Institute of Technology and Science, Pilani, K K Birla Goa Campus, Zuarinagar, Sancoale, Goa 403726, India}

\author{Md. Osama Ali}
\affiliation{Department of Physics, Birla Institute of Technology and Science, Pilani, K K Birla Goa Campus, Zuarinagar, Sancoale, Goa 403726, India}

\author{Rahul Dhungel}
\affiliation{Department of Physics, Birla Institute of Technology and Science, Pilani, K K Birla Goa Campus, Zuarinagar, Sancoale, Goa 403726, India}

\author{Ritajit Majumdar}
\affiliation{IBM Research}

\author{Joana Fraxanet Morales}
\affiliation{IBM Research}

\author{Pedro Rivero}
\affiliation{IBM Research}

\author{Rudranil Basu}
\affiliation{Department of Physics, Birla Institute of Technology and Science, Pilani, K K Birla Goa Campus, Zuarinagar, Sancoale, Goa 403726, India}

\author{Indrakshi Raychowdhury}
\affiliation{Department of Physics, Birla Institute of Technology and Science, Pilani, K K Birla Goa Campus, Zuarinagar, Sancoale, Goa 403726, India}
\affiliation{Anuradha and Prashanth Palakurhi
School of AI, Birla Institute of Technology and Science, Pilani, K K Birla Goa Campus, Zuarinagar, Sancoale, Goa 403726, India}

\author{Enrique Rico}
\affiliation{EHU Quantum Center and Department of Physical Chemistry, University of the Basque Country UPV/EHU, P.O. Box 644, 48080 Bilbao, Spain}
\affiliation{DIPC - Donostia International Physics Center, Paseo Manuel de Lardizabal 4, 20018 San Sebastián, Spain}
\affiliation{IKERBASQUE, Basque Foundation for Science, Plaza Euskadi 5, 48009 Bilbao, Spain}
\affiliation{European Organization for Nuclear Research (CERN),  Theoretical Physics Department, CH-1211 Geneva, Switzerland}

\date{December 2026}

\begin{abstract}
In a confining gauge theory the string of electric flux between two charges
can break by creating matter. In two spatial dimensions the string can also
move sideways, so that neither the appearance of charges nor the loss of flux
alone establishes a break. Here we simulate the real-time dynamics of a
$(2+1)$-dimensional $\mathbb Z_2$ gauge theory coupled to Ising matter on a
superconducting processor, with Gauss's law solved exactly, one qubit per
gauge link and no ancillas or SWAP gates. On 63 qubits, encoding 63
links, 40 matter vertices and 24 plaquettes, we observe resonant pair
creation on a seven-link string, screening of the static charges and
transverse motion of the flux. On 35 qubits we resolve charges and flux in
the same measurement. At the bare pair-creation resonance a gap with a
dynamical charge on each side opens at the center of a five-link string with
a probability of $19.3\%$, more than five times its off-resonant values. We also observe that  at resonance, the
two charges face each other across a line that no flux crosses with (the lower bound of) probability of $13.9\%$, which leaves
the two halves of the lattice separately neutral.  This observation establishes string breaking irrespective of the
transverse motion of the string with a lower bound at the resonance
that exceeds the upper bound away from the resonance by 10.4 percentage points. These results are benchmarked with the tensor-network
calculations.
\end{abstract}
\maketitle

\section{Introduction}\label{sec:introduction}
Confinement binds charges through tubes of electric flux~\cite{Wilson1977}. When dynamical matter
is present, a sufficiently energetic string can lower its energy by creating
charge pairs that screen its sources, and the string
breaks~\cite{Bali2005,GliozziRago2005,Hebenstreit2013,Pichler2016,Verdel2020}. This process is
intrinsically a real-time, nonperturbative phenomenon, and it is difficult to
follow with Euclidean Monte Carlo methods. Quantum simulators offer a direct
route to such dynamics~\cite{Banuls2020,Zohar2022,Bauer2023,DiMeglio2024,Halimeh2025,HalimehMueller2025}, and
gauge theories and related lattice field theories have been simulated on
trapped-ion, cold-atom and superconducting platforms, for the most part in one
spatial dimension~\cite{Martinez2016,Yang2020,Zhou2022,Su2023,Wang2022,Nguyen2022,Farrell2023PRD,Ciavarella2023,Farrell2024PRD,Zemlevskiy2025,Schuhmacher2025,Alexandrou2025,Mildenberger2025,De2024,Ciavarella2025,Liu2025},
including the preparation and the scattering of hadron wave packets in a
$\Ztwo$ gauge theory on trapped-ion
computers~\cite{Davoudi2024Quantum,Davoudi2026} and
the hadron dynamics of a non-Abelian theory on a superconducting
processor~\cite{Ilcic2026}. For an SU(2) gauge theory in one dimension, the
statics and the real-time dynamics of string breaking have been computed
with tensor networks~\cite{Gupta2026}.
In more than one spatial dimension string breaking
competes with a second mechanism that is absent in a chain, the magnetic plaquette
interactions. These deform the path of the string and allow it to fluctuate
transversally, which gives the flux tube a finite width and underlies its
roughening~\cite{Luscher1981,LuscherMunsterWeisz1981,Caselle2021}. The $(2+1)$-dimensional $\Ztwo$ gauge theory coupled to Ising
Higgs matter is the simplest lattice model that contains both
mechanisms~\cite{Kogut1979,FradkinShenker1979}. Its local Hilbert space is
finite, its phase diagram has confined, Higgs and deconfined
regimes~\cite{FradkinShenker1979,Tupitsyn2010,Wu2012,XuRakovszky2025}, and its
Hamiltonian maps directly onto qubits, without the truncation or the
quantum-link formulation that continuous gauge groups
require~\cite{ChandrasekharanWiese1997}. For the same reason, $\Ztwo$ gauge
theories serve as test beds for proposals and algorithms, for instance for
analog simulation with trapped ions~\cite{Davoudi2020}, for implementation
schemes with dynamical matter~\cite{Schweizer2019,Homeier2023}, for phase diagrams at
finite density~\cite{Davoudi2023} and for the thermodynamics of
nonequilibrium processes~\cite{Davoudi2024PRL}. The roughening, the breaking and the
plaquette-driven motion of strings in $(2+1)$-dimensional lattice gauge
theories have been addressed in recent theoretical
studies~\cite{Borla2025,DiMarcantonio2026,Xu2025,Tian2025,Cataldi2026}. In
particular, string breaking between two static charges in the $\Ztwo$ theory
with the matter integrated out has been analyzed with matrix product
states~\cite{Borla2025}.

The second mechanism changes what it takes to recognize a broken string in
the course of the time evolution. In one spatial dimension there is only one
path between the sources, and an empty link on this path disconnects them.
In two spatial dimensions a plaquette flip can empty the same link by moving
a portion of the string to the next row, which leaves the charge at every
vertex unchanged. Even when a charge is found at each end of the empty link,
the flux may still go around it. Configurations with identical occupations of
a link and of its two end vertices can thus contain a severed string or an
intact one [Fig.~\ref{fig:cut35}(b) and (c)]. To distinguish them one has to
follow the flux across the entire width of the lattice, together with the
positions of the charges.

Digital quantum processors have recently begun to access this physics.
Cochran \emph{et al.} observed charge motion, transverse string fluctuations and
a string-breaking resonance with 17 link qubits and 18
ancillas~\cite{Cochran2025}. Gyawali \emph{et al.} used 81 qubits to study
disorder-free localization~\cite{Smith2017} and superpositions of gauge
sectors~\cite{Gyawali2026}. Cobos \emph{et al.} followed string dynamics of a
$\Ztwo$-Higgs model with explicit matter on heavy-hexagonal hardware, in which
the plaquette term was omitted because of its circuit cost~\cite{Cobos2025}.
Trapped-ion experiments have followed the thermalization of a
$(2+1)$-dimensional $\Ztwo$ gauge theory~\cite{Mueller2025}, and have
observed glueball excitations and string
breaking~\cite{Xu2026} and the string dynamics of a U(1) theory with a tunable
plaquette term~\cite{Joshi2026}, and string breaking has been observed on a
Rydberg-atom simulator~\cite{GonzalezCuadra2025}. The static potential of
$(2+1)$-dimensional quantum electrodynamics with dynamical fermions,
including its string-breaking regime, has been computed variationally on a
trapped-ion computer~\cite{Crippa2026}. Gandon \emph{et al.} used
dual height variables to follow the transverse fluctuations of a string in a
pure $(2+1)$-dimensional U(1) quantum link model on a digital quantum
computer~\cite{Gandon2026}, and in a pure non-Abelian gauge theory the
breaking of an adjoint string and its oscillation have been studied with
separate plaquette observables~\cite{CiavarellaAdjoint2026}. Non-Abelian
string breaking has also been followed in real time on a ladder of plaquettes
with trapped-ion qudits~\cite{John2026} and studied in the ground state of a
single plaquette with dynamical fermions on fluxonium
qubits~\cite{Liegener2026}. Closest to the present work, Stelea \emph{et al.} simulated strings
with static and dynamical endpoints on a $5\times4$ lattice with an explicit
plaquette term, using 63 qubits for 31 links, 20 matter sites and 12
ancillas, and reported enhanced matter occupation inside the string near the
pair-creation resonance~\cite{Stelea2026}.

These experiments differ in how the theory is encoded into qubits. Keeping an explicit
matter register, and possibly ancillas that mediate the multi-body
interactions~\cite{Zohar2017}, makes local Gauss-law violations
measurable, which supplies error
detection~\cite{Stryker2019,Rajput2023,Carena2024,GustafsonLamm2023,Spagnoli2026,Spagnoli2026Qudit,Yao2026,PatoKlco2026}
and a natural reference for noise
rescaling. In such a redundant register, gauge-violating errors can also be
suppressed by energy penalties, dynamical decoupling or repeated measurements
of the symmetry~\cite{HalimehHauke2020,Halimeh2021,HalimehHauke2022,Lamm2020,Nguyen2022,Kasper2023,Wauters2025}.
The alternative is to solve Gauss's law before the simulation, as the
loop-string-hadron formulation does for the non-Abelian constraints of SU(2)
and SU(3) gauge theories~\cite{RaychowdhuryStryker2020PRD,RaychowdhuryStryker2020PRR,Kadam2023,Kadam2025,Kadam2026}. In a
fixed charge sector the matter configuration is determined by the electric
flux on the incident links, so that the whole physical Hilbert space is carried
by one qubit per link and the matter occupation is read out from four-link star
operators~\cite{Cochran2025}. This choice devotes every qubit to physical
degrees of freedom and therefore reaches a larger lattice at fixed register
size. It has a second consequence, which we exploit here. A single
measurement of the electric flux on all links also gives the matter
occupation at every vertex, so that every shot is a joint snapshot of where
the flux is and where the charges are. The price is the absence of
independent gauge checks, and the noise has to be mitigated on the
observables themselves.

\subsection*{Summary of the results}
We implement the link-only $\Ztwo$-Higgs Hamiltonian on 63 qubits of an IBM
Nighthawk r2 processor. The square grid of the processor is identified with the
medial lattice of the gauge lattice, on which each site is a gauge link and
alternating faces are matter stars and magnetic plaquettes. All four-body
interactions are then nearest-neighbour, and a second-order product formula for
63 links, 40 matter vertices and 24 plaquettes requires neither ancillas nor
SWAP routing. To our knowledge, this is the largest gauge-link register so far
on which both matter and magnetic-plaquette interactions are evolved. The
initial state is a seven-link electric string joining two static charges on
opposite boundaries, with no dynamical matter present anywhere on the lattice.
We observe its evolution for
four values of the electric coupling $g$ across the bare pair-creation
resonance $g=2h$, in circuits of up to 17 steps and more than five thousand
two-qubit gates.

Without Gauss-law postselection, the burden of noise mitigation falls on the
observables themselves. We use the symmetry-aware operator decoherence
renormalization developed in the companion paper~\cite{BasuLoopString2026}. The scheme uses depth-matched echo circuits to calibrate an affine response for each symmetry orbit of local link and star operators, and acceptance criteria fixed before any comparison with classical data determine which channels are reported.
The classical baseline is obtained using Pauli propagation of the same finite-step circuit at two truncation budgets.
The comparison isolates hardware and mitigation errors from
product-formula error, and the agreement between the two budgets flags where
the baseline itself is reliable.

On the 63-link lattice the main observations are as follows. On the accepted channels, mitigation
brings the four-body star expectation values, and hence the local matter
occupations, into close agreement with the classical baseline. At the
resonance, the matter occupation in the interior of the string grows steadily
over the accessible time window, in contrast to the off-resonant couplings,
and matter also accumulates at the positions of the static charges,
consistent with the onset of screening. This is the local signature of pair
creation on the string. At weak electric coupling the flux leaves the initial
path far faster than hopping alone would allow, which is the signature of the
plaquette-driven transverse motion of the string. These local observables
show where charges are created and where flux is lost. Whether the string
between the sources is severed is a question about their correlations.

We answer it in a second experiment on 35 qubits, in which charges and flux
are resolved jointly. A five-link string is evolved with a larger hopping,
and we determine the probability $P_{\rm gap}$ that its central link is empty
while each of its two end vertices carries a dynamical charge. At $hT=1.05$
this probability is $19.3\%$ at the bare resonance $g=2h$, compared with $1.1\%$ at $g=0$
and $3.4\%$ at $g=4h$, and it is more than twice the value expected if the
pair and the vacancy were uncorrelated.

We then test whether the flux goes around this gap, by requiring in
addition that
every link crossed by a line drawn between the two charges be empty. No path
of electric flux can then join the static sources, and by Gauss's law each
half of the lattice is separately neutral. The string has then broken into
two neutral parts. We bound the probability $P_{\rm cut}$ of this
configuration from below by a quantity $L$ in which every other occurrence of
flux on the line is counted against a break. The bound holds for every state
of the register and assumes no independence of the links, so that a positive
$L$ establishes string breaking whatever path the flux may take. In a second
measurement, acquired independently of the first one, we find $L=13.9\%$ at
the bare resonance. At least $73\%$ of the charged gaps are thus
disconnections of the static charges. At $g=4h$ the same probability cannot
exceed $3.5\%$, and the lower bound at the resonance exceeds this upper bound
by $10.4$ percentage points. Because the string can also break elsewhere,
$L$ is a conservative estimate of the probability that the string is broken
at this time.
The two data sets comprise $7.1$ and $10.2$ million
shots, in circuits of up to 656 two-qubit gates. Both agree with
matrix-product-state simulations of the same circuits, and control states in which the flux is rerouted around
the gap, or is absent across the cut, are told apart as predicted. A
transverse displacement of an unbroken string cannot produce this signal.

Earlier experiments in two spatial dimensions identified string breaking
through the local charge density~\cite{Cochran2025}, through the probability
that a given path is fully occupied together with the matter
density~\cite{Xu2026}, or through the frequencies of specified string and
broken-string configurations in snapshots~\cite{GonzalezCuadra2025}. The
criterion used here refers to no particular path. It requires that no link of
a transverse cut carry flux while a charge sits on each side of it, and it
thereby separates the breaking of the string from its transverse motion
within one measurement. We observe it at the bare pair-creation resonance,
with the magnetic plaquette interaction present.

The paper is organized as follows. Section~\ref{sec:model} introduces the
$\Ztwo$ gauge theory with Ising matter and solves Gauss's law to obtain the
link-only Hamiltonian. It then formulates this Hamiltonian on the medial
lattice, describes the mapping of the medial lattice to the Nighthawk
processor together with the gauge lattice that the 63 qubits encode. Section~\ref{sec:strang} gives
the product formula and its circuit. The initial state and the observables
are defined in Sec.~\ref{sec:observables}. Section~\ref{sec:results}
summarizes the noise mitigation and the classical reference and presents the
results of the 63-qubit experiment. Section~\ref{sec:35} presents the
35-qubit experiment and the observation of string breaking, and
Sec.~\ref{sec:conclusion} contains our conclusions.
The appendices contain the proof that the link-only formulation is
equivalent to the gauge-redundant one (Appendix~\ref{app:isometry}), the
relation to earlier experiments (Appendix~\ref{sec:prior}), the details and
the statistics of the noise mitigation (Appendix~\ref{app:odr}),
benchmarks on lattices of 12 and 31 links (Appendix~\ref{app:exact31}), the
protocol, the bounds and the controls of the joint measurements on 35 links
(Appendix~\ref{app:joint35}), their dependence on the lattice size and on
the time step (Appendix~\ref{app:sizes}), and the limitations of the
measurements (Appendix~\ref{app:limits}).

\section{\texorpdfstring{$\mathbb Z_2$}{Z2}-Higgs model on the medial lattice}\label{sec:model}

\subsection{\texorpdfstring{$\mathbb Z_2$}{Z2} gauge theory with Ising matter}
\begin{figure*}[t]
\centering
\includegraphics[width=.86\textwidth]{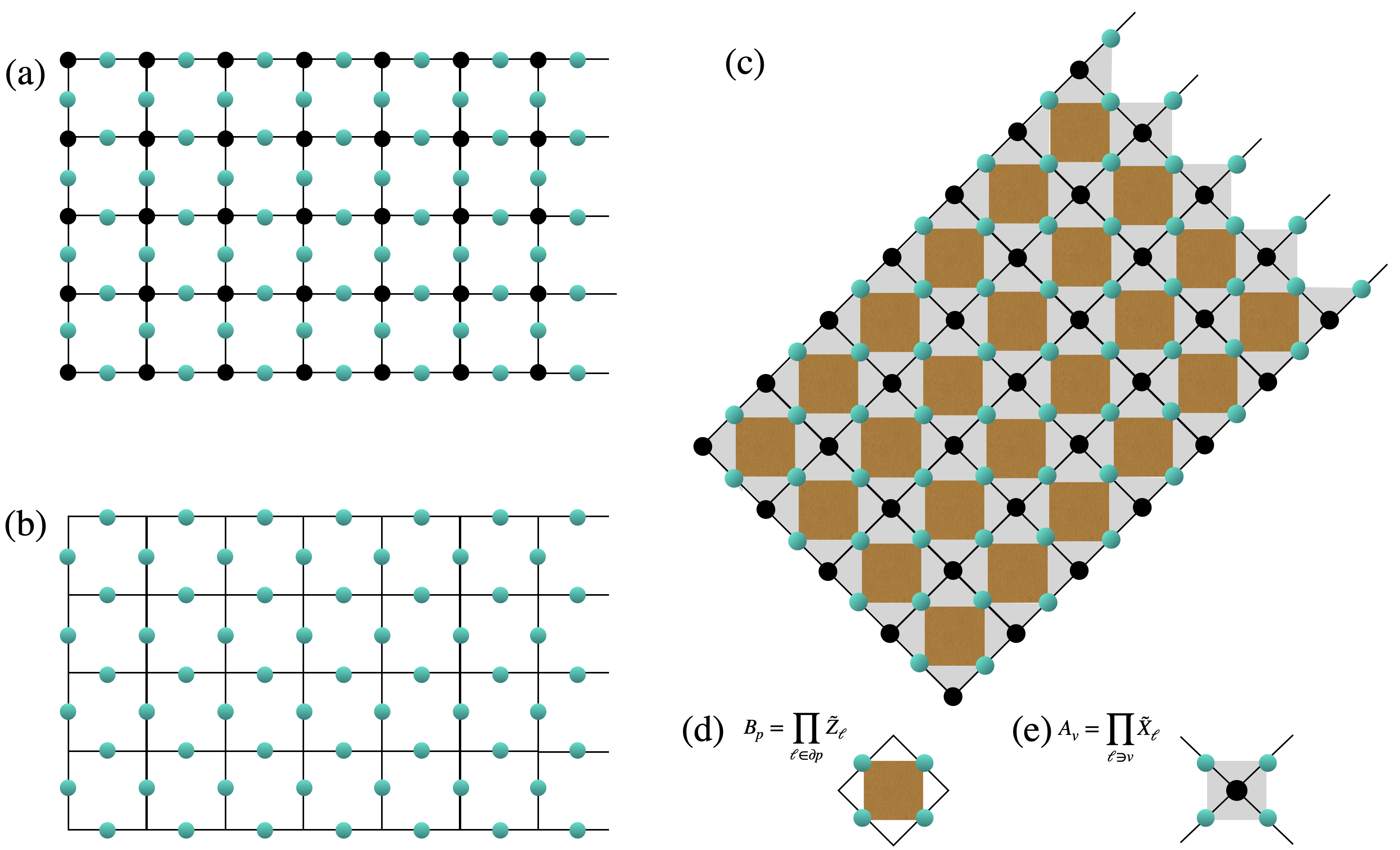}
\caption{Link-only formulation of the $\mathbb Z_2$-Higgs model, illustrated
on a rectangular portion of the square lattice. (a) Gauge-redundant
formulation: Ising matter resides on the vertices (black) and the gauge field
on the links (green). (b) After Gauss's law is solved the matter spins are
eliminated, and one qubit per link remains. (c) The same link qubits on the
medial lattice, drawn with the gauge lattice rotated by $45^\circ$. The qubits
form a square grid whose faces alternate between stars (gray), each centered
on a vertex of the gauge lattice, and plaquettes (brown). The stars of the
boundary vertices are truncated. (d) The plaquette operator $B_p$ and (e) the
star operator $A_v$ act on the qubits at the four corners of a face. The
lattice shown here serves as an illustration of the scheme. The lattice that
is simulated in the experiment is shown in
Fig.~\ref{fig:nighthawk}.}\label{fig:scheme}
\end{figure*}

We consider the Hamiltonian formulation~\cite{KogutSusskind1975,Kogut1979} of
Wegner's $\Ztwo$ gauge theory~\cite{Wegner1971} coupled to Ising matter, the
gauge--Higgs model whose phase diagram was established by Fradkin and
Shenker~\cite{FradkinShenker1979}. On a square lattice with open boundaries,
an Ising matter spin with Pauli operators $\tau_v^\alpha$ resides on every
vertex $v$ and a gauge spin with Pauli operators $\sigma_\ell^\alpha$ on every
link $\ell=(v,w)$, as shown in Fig.~\ref{fig:scheme}(a). Setting $\hbar=1$ and
the lattice spacing to one, the Hamiltonian is
\begin{align}\label{eq:redundant}
H_{\rm full}={}&-g\sum_\ell\sigma_\ell^x
-J\sum_{\ell=(v,w)}\tau_v^z\sigma_\ell^z\tau_w^z\nonumber\\
&-h\sum_v\tau_v^x-K\sum_p\prod_{\ell\in\partial p}\sigma_\ell^z.
\end{align}
We work in the electric basis, in which $\sigma_\ell^x=-1$ denotes a link that
carries electric flux and $\tau_v^x=-1$ a vertex occupied by a matter charge.
The first term is the electric energy: every occupied link costs $2g$, so that
$g$ acts as a string tension. The third term is the matter energy, with a cost
$2h$ per charge. The gauge--matter coupling $J$ flips the flux on a link
together with the charges at its two ends, and thereby moves a charge, or
creates or annihilates a pair of charges, across that link. The last term is
the magnetic energy of the elementary plaquettes $p$, which makes closed loops
and the transverse position of a string dynamical. For $J=0$ the matter is
static and the model reduces to the pure gauge theory~\cite{Wegner1971}.

\subsection{Gauss's law}
The Hamiltonian is invariant under the local transformations generated by
\begin{equation}\label{eq:gauss}
 G_v=\tau_v^x\prod_{\ell\ni v}\sigma_\ell^x,
 \qquad [H_{\rm full},G_v]=0,\qquad [G_v,G_w]=0,
\end{equation}
where the product runs over the links incident on $v$. The Hilbert space
therefore decomposes into sectors labeled by the conserved eigenvalues
$\eta_v=\pm1$,
\begin{equation}\label{eq:fullspace}
 G_v\ket{\psi}=\eta_v\ket{\psi}\qquad\text{for all }v.
\end{equation}
Equation~\eqref{eq:fullspace} is Gauss's law: the parity of the electric flux
leaving a vertex equals the parity of the charge at that vertex, up to the
sign $\eta_v$. A vertex with $\eta_v=+1$ carries no background charge, and a
vertex with $\eta_v=-1$ hosts a static external charge. The labels $\eta_v$
are fixed by the initial state and never change. They must be distinguished
from the dynamical matter occupation, which evolves in time.

On a lattice with $N_\ell$ links and $N_v$ vertices, the register of
Eq.~\eqref{eq:redundant} contains $N_\ell+N_v$ qubits. The $N_v$ constraints
of Eq.~\eqref{eq:fullspace} are independent, since each involves a different
matter spin, and a sector of fixed $\eta$ has dimension $2^{N_\ell}$. All the
remaining states of the register are unphysical for the chosen sector.

\subsection{Solving Gauss's law}
Because the physical sector has the dimension of the link register alone, the
matter spins can be eliminated exactly. This is the Hamiltonian counterpart of
the unitary gauge~\cite{FradkinShenker1979}. It leads to a spin model on the
links that coincides with the toric code in a two-component magnetic
field~\cite{Kitaev2003,Trebst2007,Tupitsyn2010,Wu2012}, and it is the representation
used in the experiment of Ref.~\cite{Cochran2025} and in the tensor-network
study of string breaking of Ref.~\cite{Borla2025}. Analogous eliminations are
known for fermionic matter~\cite{ZoharCirac2018,Irmejs2023}, and Gauss's law
has likewise been solved to remove redundant degrees of freedom in U(1) gauge
theories~\cite{KaplanStryker2020,Haase2021}. For non-Abelian
gauge groups, the loop-string-hadron formulation solves the non-Abelian Gauss
law at every site and works with local gauge-invariant degrees of freedom,
which remain subject to an Abelian constraint on the
links~\cite{RaychowdhuryStryker2020PRD,RaychowdhuryStryker2020PRR,Kadam2023,Kadam2025,Kadam2026}.
It has been used for a simulation of SU(2) hadron dynamics on a
superconducting processor~\cite{Ilcic2026} and for tensor-network
calculations of string breaking~\cite{Gupta2026}. We give the
derivation in order to fix the sign of the sources, the boundary terms and the
observables that are measured.

Gauss's law determines the matter configuration once the electric flux on
every link is given. Within a sector, Eq.~\eqref{eq:fullspace} can be read as
an operator identity for the matter spin,
\begin{equation}\label{eq:matterrestore}
 \tau_v^x=\eta_v A_v,\qquad
 A_v=\prod_{\ell\ni v}\sigma_\ell^x,
\end{equation}
where $A_v$ is the star operator of the vertex $v$. The matter energy thus
becomes a product of the link operators around each vertex. The remaining
terms are expressed through the dressed link operators
\begin{equation}\label{eq:linkops}
 \Xt_{vw}=\sigma^x_{vw},\qquad
 \Zt_{vw}=\tau_v^z\sigma^z_{vw}\tau_w^z.
\end{equation}
Both commute with every $G_v$ and therefore act within a sector. On a given
link they anticommute and square to the identity, and operators on different
links commute, so that $\{\Xt_\ell,\Zt_\ell\}$ is a set of independent Pauli
operators, one pair per link. The gauge--matter coupling in
Eq.~\eqref{eq:redundant} is simply $\Zt_\ell$. Around a plaquette every
$\tau_v^z$ appears twice, which gives
$\prod_{\ell\in\partial p}\Zt_\ell=\prod_{\ell\in\partial p}\sigma_\ell^z$.
Substituting these relations, the Hamiltonian restricted to the sector $\eta$
reads
\begin{equation}\label{eq:singlet}
 \boxed{\begin{aligned} H_{\mathrm{sing}}={}&-g\sum_\ell\Xt_\ell-J\sum_\ell\Zt_\ell\\
 &-h\sum_v\eta_v A_v-K\sum_pB_p,\end{aligned}}
\end{equation}
with $A_v=\prod_{\ell\ni v}\Xt_\ell$ and $B_p=\prod_{\ell\in\partial p}\Zt_\ell$.
Equation~\eqref{eq:singlet} acts on $N_\ell$ qubits, one per link, as
sketched in Fig.~\ref{fig:scheme}(b). It involves no approximation: the map
between the physical sector of Eq.~\eqref{eq:redundant} and the link register
is an isometry, given explicitly in Appendix~\ref{app:isometry}. Spectra,
amplitudes and all gauge-invariant expectation values coincide. In this
representation the matter is not absent. The gauge--matter coupling has
become a single-qubit field, and the matter energy a multi-link star
interaction in which the background charges enter as the signs $\eta_v$.

The electric flux and the dynamical matter occupation follow from
Eqs.~\eqref{eq:matterrestore} and~\eqref{eq:linkops} as
\begin{equation}\label{eq:occupations}
 n_\ell=\frac{1-\Xt_\ell}{2},\qquad
 n_v=\frac{1-\eta_v A_v}{2}.
\end{equation}
The matter occupation of a vertex is therefore read out from the parity of
the electric flux on its incident links. The sign $\eta_v$ separates an
external charge from dynamical matter: at a source vertex an odd number of
occupied links corresponds to $n_v=0$. Since every link has two end points,
the product of all star operators is the identity, and
\begin{equation}\label{eq:globalparity}
 \prod_v A_v=\mathbb I,\qquad
 \prod_v(1-2n_v)=\prod_v\eta_v .
\end{equation}
The total dynamical matter parity is conserved and, with two static sources,
even. This holds identically for every state of the link register, which has
two consequences for the experiment. First, no state of the register is
unphysical, so that a vertex with $A_v\neq\eta_v$ is a matter excitation and
not a violation of Gauss's law. Second, the register offers no redundant
check operator on which measured bit strings could be postselected.

\subsection{Medial lattice}\label{sec:medial}
The Hamiltonian~\eqref{eq:singlet} consists of fields on single links and of
products over the links of a star or of a plaquette. These supports take a
simple geometric form on the medial lattice, whose sites are the midpoints of
the links of the gauge lattice. Two sites of the medial lattice are joined by
an edge when the corresponding links meet at a vertex and bound the same
plaquette. For the square lattice the medial lattice is again a square
lattice, rotated by $45^\circ$ with respect to the gauge lattice
[Fig.~\ref{fig:scheme}(c)]. Its faces are of two kinds, which alternate in a
checkerboard pattern. A face that surrounds a vertex of the gauge lattice has
the four links of the star $A_v$ at its corners [Fig.~\ref{fig:scheme}(e)],
and a face that is centered on a plaquette has the four links of $B_p$ at its
corners [Fig.~\ref{fig:scheme}(d)]. A vertex on an open boundary has fewer
links, and its star is a truncated face.

We label the sites of the medial lattice by $i$ and denote by $X_i$ and $Z_i$
the Pauli operators of the qubit at site $i$, which represent $\Xt_\ell$ and
$\Zt_\ell$ of the corresponding link. Equation~\eqref{eq:singlet} then reads
\begin{equation}\label{eq:medialH}
\begin{aligned}
 H={}&-\sum_{i}\left(gX_i+JZ_i\right)
 -h\sum_{s\in\mathcal S}\eta_s\prod_{i\in s}X_i\\
 &-K\sum_{p\in\mathcal P}\prod_{i\in p}Z_i ,
\end{aligned}
\end{equation}
where $\mathcal S$ is the set of star faces, including the truncated ones at
the boundary, and $\mathcal P$ is the set of plaquette faces. Every term of
Eq.~\eqref{eq:medialH} acts on a single site or on the corners of a single
face. A processor whose qubits form a square grid with nearest-neighbor
couplers therefore realizes the medial lattice directly. Each qubit is a
gauge link, each coupler joins two links that are neighbors both in a star
and in a plaquette, and neither ancillas nor SWAP gates are needed to bring
the qubits of an interaction together. The same arrangement of qubits on the
vertices of a square grid with two kinds of faces is familiar from Wen's
plaquette model~\cite{Wen2003} and from realizations of the toric code on
superconducting processors~\cite{Satzinger2021}. In the bulk, the star and
plaquette operators are the stabilizers of the surface
code~\cite{Kitaev2003,Fowler2012,Stephens2014,GoogleQEC2025}.

\subsection{Mapping to the Nighthawk processor}\label{sec:nighthawk}
The Nighthawk processor has 120 qubits on a square lattice, in which tunable
couplers connect every qubit to its nearest neighbors~\cite{IBMNighthawk2025}.
Its coupling graph is the medial lattice of Sec.~\ref{sec:medial}, and a block
of its qubits simulates a region of the gauge lattice with one link per qubit.
Because the medial lattice is rotated by $45^\circ$, a rectangular block of
qubits does not correspond to a rectangular region of the gauge lattice. It
corresponds to a diamond-shaped region that is bounded by staircases along
the two diagonals.

\begin{figure*}[t]
\centering
\includegraphics[width=.86\textwidth]{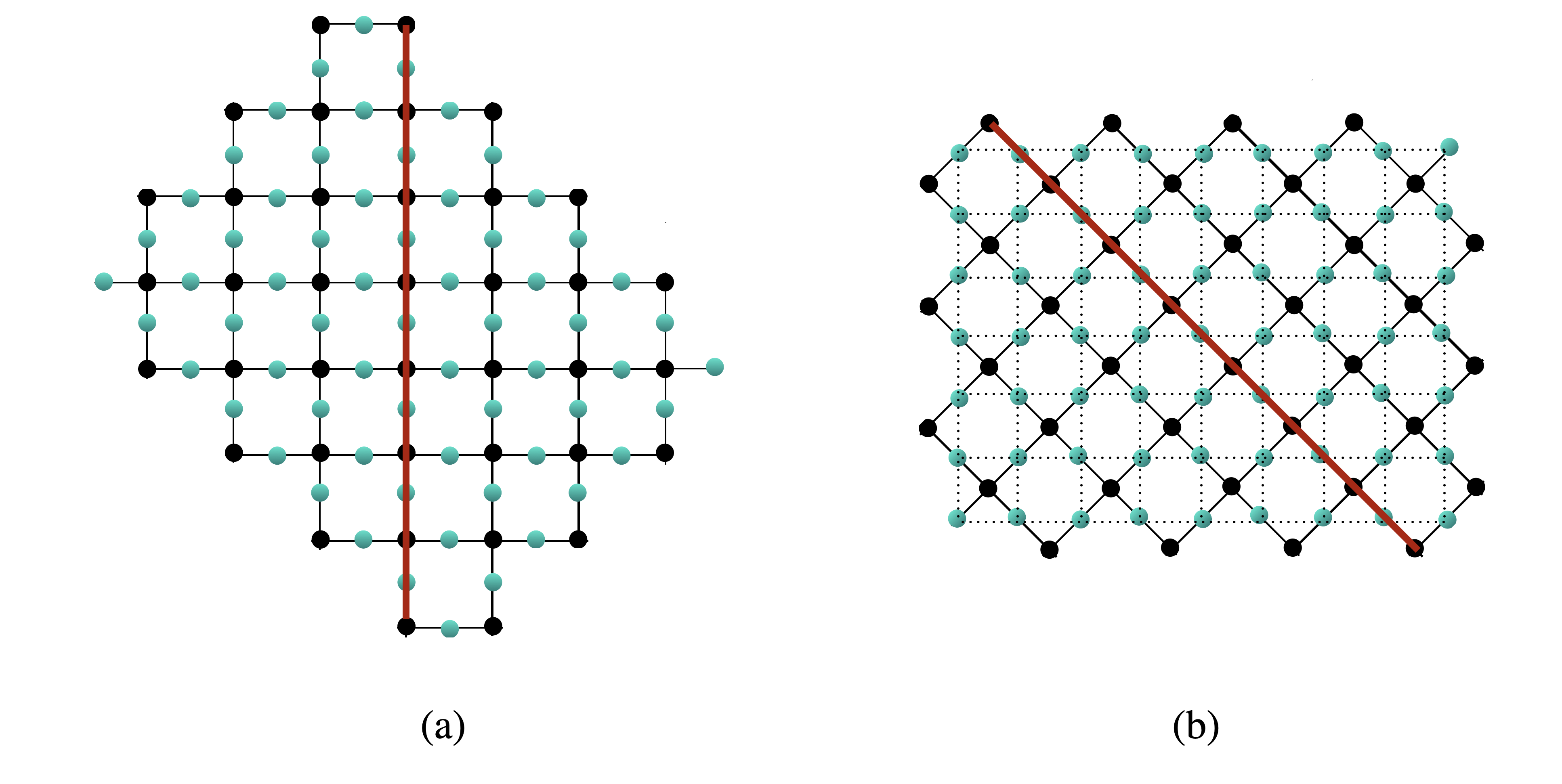}
\caption{Lattice simulated on the Nighthawk processor, and initial state.
(a) The gauge lattice. Black dots are the vertices, which host the matter,
and green dots are the link qubits. The region has 63 links and 24
plaquettes. Of its 40 vertices, 38 are drawn: the two outermost links, at
the left and right tips, end at the vertices $(0,0)$ and $(8,-1)$, which
have no other link. The red line is the initial electric string of
Sec.~\ref{sec:observables}. It occupies the seven links of the line $x=4$
and joins the vertices $(4,3)$, at the top, and $(4,-4)$, at the bottom,
which carry the static charges, $\eta_v=-1$. The six vertices between them
form the interior of the string. (b) The same lattice on the block of
$9\times7$ processor qubits. Dotted lines are the couplers of the
processor, which form the medial lattice. Solid lines are the links of the
gauge lattice, which appears rotated by $45^\circ$ with respect to panel
(a), and every link passes through one qubit. A face of the dotted grid
that contains a vertex is a star, and the remaining 24 faces are
plaquettes. The 14 vertices outside the block are the boundary vertices
with two links. The coordinate $r$ increases from left to right and $c$
from bottom to top, so that the corner qubits $q=0$ (bottom left) and
$q=62$ (top right) are the two outermost links of panel (a). The initial
string runs along the diagonal $r+c=7$ through the qubits
$q=13,19,25,31,37,43$ and $49$.}\label{fig:nighthawk}
\end{figure*}

We use a block of $9\times7$ qubits, shown in Fig.~\ref{fig:nighthawk}(b). Its
qubits are labeled by two integers, $r\in\{0,\dots,8\}$ along the long side
and $c\in\{0,\dots,6\}$ along the short side, and carry the index $q=7r+c$.
The qubit $(r,c)$ represents the link of the gauge lattice whose midpoint is
\begin{equation}\label{eq:medialmap}
 \bm m(r,c)=\left(\frac{r+c+1}{2},\,\frac{c-r}{2}\right),
\end{equation}
in units of the lattice spacing. The link is parallel to the $x$ axis,
joining the vertices $\bm m\mp(\tfrac12,0)$, when $r+c$ is even, and parallel
to the $y$ axis, joining $\bm m\mp(0,\tfrac12)$, when $r+c$ is odd. The 32
links of the first kind and the 31 links of the second kind form the gauge
lattice of Fig.~\ref{fig:nighthawk}(a), in which $x$ increases to the right
and $y$ upwards, and the vertices are labeled by their integer coordinates
$(x,y)$. A straight line of links in Fig.~\ref{fig:nighthawk}(a) is a
diagonal of the block of qubits in Fig.~\ref{fig:nighthawk}(b).

The gauge lattice that is accessed by the 63 qubits has eight rows of
vertices, $-4\le y\le3$, which contain $2,4,6,8,8,6,4$ and $2$ vertices from
top to bottom, 40 in total. Of these, 24 are bulk vertices with four links. A
further 14 lie on the staircase boundary and retain two links, and the
remaining two, $(0,0)$ and $(8,-1)$, terminate single links at the left and
right tips of the region. The lattice contains 24 complete plaquettes,
arranged in seven rows of $1,3,5,6,5,3$ and $1$. In summary,
\begin{equation}\label{eq:geometrycount}
 (N_\ell,N_v,N_p)=(63,40,24),\qquad N_v-N_\ell+N_p=1,
\end{equation}
where the second relation is Euler's formula for a simply connected planar
region. A register with explicit matter would require $N_\ell+N_v=103$ qubits
for the same lattice, before any ancillas.

In terms of the block of qubits, the $8\times6=48$ faces divide equally into
24 star faces and 24 plaquette faces. The face with the corners $(r,c)$,
$(r+1,c)$, $(r,c+1)$ and $(r+1,c+1)$ is a star face when $r+c$ is even, in
which case it represents the vertex
$(x,y)=\big(\tfrac{r+c}{2}+1,\tfrac{c-r}{2}\big)$, and a plaquette face when
$r+c$ is odd.
The star of a boundary vertex with two links is a pair of
neighboring qubits on the edge of the block, and the star of each of the two
outermost vertices is a single corner qubit, $q=0$ or $q=62$. For this
lattice the first sum in Eq.~\eqref{eq:medialH} runs over the 63 qubits, the
set $\mathcal P$ contains the 24 plaquette faces, and the set $\mathcal S$
contains 40 star supports: 24 faces, 14 pairs on the edges and the two corner
qubits. The star terms of the boundary vertices are retained with their
reduced support, as required by Eq.~\eqref{eq:matterrestore}. For the two
corner qubits the star term is a single-qubit field, which adds to the
electric field on that link. Incomplete plaquettes on the boundary do not
correspond to closed loops of the gauge lattice and are absent.

The experiment is performed on the backend \texttt{ibm\_phoenix}, a Nighthawk
r2 processor. The block is the contiguous region of $9\times7$ qubits whose
corner qubits have the physical indices 33, 39, 113 and 119, and the central
link $q=31$ is placed on the physical qubit 76.

No SWAP gates are needed for any term of Eq.~\eqref{eq:medialH}. The
construction applies to any rectangular block of a square-grid processor: a
block of $R\times C$ qubits encodes $RC$ links, and its $(R-1)(C-1)$ faces
divide, up to rounding, equally into bulk stars and plaquettes. The results
of Secs.~\ref{sec:strang}--\ref{sec:results} concern this 63-qubit block. A
second block of $5\times7$ qubits, constructed in the same way, is used in
Sec.~\ref{sec:35}. A detailed comparison of the
framework and of the results with the existing literature is given in
Appendix~\ref{sec:prior}.

\section{Second-order product formula and its circuit}\label{sec:strang}
The time evolution under the Hamiltonian~\eqref{eq:medialH} is approximated
by a second-order product
formula~\cite{Lloyd1996,Strang1968,Suzuki1991}. The form of the Hamiltonian on
the medial lattice fixes both the splitting and the circuit: all multi-qubit
terms commute with each other, and each of them acts on a single face of the
processor grid. The resulting circuit is summarized in Fig.~\ref{fig:circuit}.

\subsection{Splitting of the Hamiltonian}
We separate the Hamiltonian into its one-link and its multi-link part,
\begin{align}\label{eq:split}
H_1&=-\sum_\ell(g\Xt_\ell+J\Zt_\ell),\\
H_4&=-h\sum_v\eta_v A_v-K\sum_pB_p.\nonumber
\end{align}
Any two star operators commute, and so do any two plaquette operators. A star
and a plaquette share either no link or two links, so that $[A_v,B_p]=0$. All
terms of $H_4$ therefore commute with each other, and the evolution under
$H_4$ factorizes exactly into rotations generated by the individual stars and
plaquettes. The evolution under $H_1$ factorizes over the links. With
$W_s=e^{-isH_1}$ and $V_s=e^{-isH_4}$,
\begin{equation}\label{eq:WV}
 W_s=\prod_\ell e^{is(g\Xt_\ell+J\Zt_\ell)},\qquad
 V_s=\prod_v e^{ish\eta_vA_v}\prod_p e^{isKB_p},
\end{equation}
and both are implemented without approximation. The only source of
product-formula error is that $H_1$ and $H_4$ do not commute. We use the
symmetric formula
\begin{align}\label{eq:strang}
S_2(\dt)&=W_{\dt/2}V_{\dt}W_{\dt/2},\\
U(T)&\simeq S_2(\dt_n)\cdots S_2(\dt_1),\nonumber
\end{align}
with $T=\sum_{j=1}^n\dt_j$. The error of a single step is of order $\dt^3$,
and the error accumulated over a fixed time $T$ decreases as
$\dt^2$~\cite{Suzuki1991,Childs2021}. The leading error terms are the double
commutators $[H_1,[H_1,H_4]]$ and $[H_4,[H_4,H_1]]$.

\begin{figure*}[t]
\centering
\includegraphics[width=\textwidth]{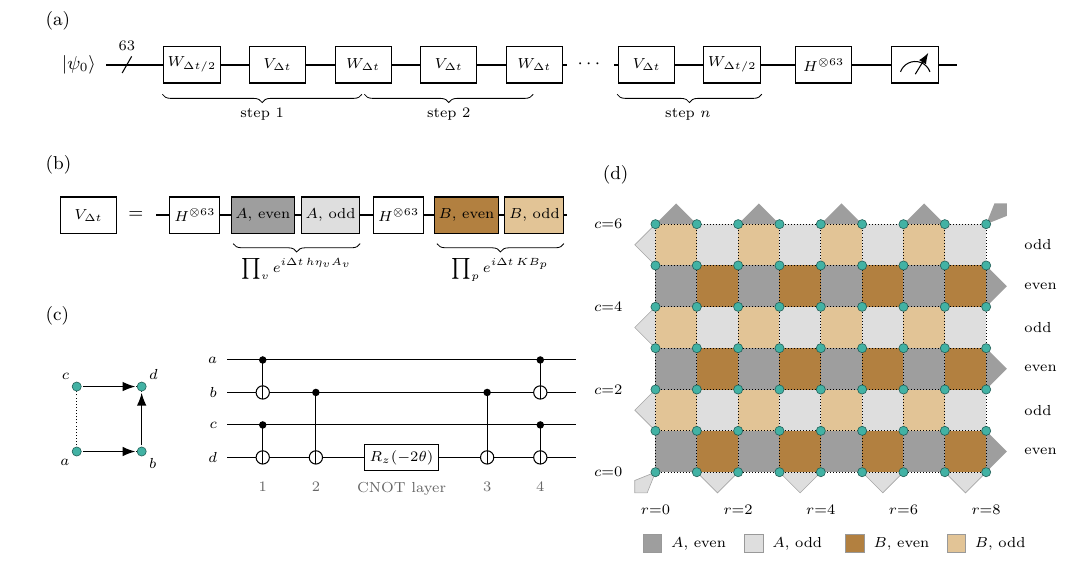}
\caption{Circuit for the second-order product formula. (a) Structure of an
$n$-step circuit on the 63 qubits, drawn for equal steps $\dt$. $W$ denotes a
layer of one-link rotations, Eq.~\eqref{eq:onebody}, and $V$ the block of
star and plaquette rotations. The half steps of consecutive steps combine
into a single layer $W_{\dt}$. All observables are read out in the $X$ basis.
(b) The block $V_{\dt}$ consists of four sub-blocks with four layers of CNOT
gates each: the star rotations in the even and in the odd strips of the
block, enclosed by two layers of Hadamard gates, and the plaquette rotations
in the even and in the odd strips. (c) Circuit for the rotation
$e^{i\theta Z_aZ_bZ_cZ_d}$ on the four qubits of a face. The arrows on the
face point from the control to the target qubit of the CNOT gates, and the
numbers give the CNOT layer. (d) Assignment of the faces of the block of
qubits of Fig.~\ref{fig:nighthawk}(b) to the four sub-blocks. Gray faces are
stars and brown faces are plaquettes. Dark and light shades distinguish the
strips of faces with even and with odd $c$. The triangles on the edges are
the two-link stars of the boundary vertices, and the marks at the two corners
are the single-link stars.}\label{fig:circuit}
\end{figure*}

The half steps of two consecutive Strang steps are generated by the same
operator and combine,
\begin{equation}\label{eq:merge}
 W_{\dt_{j+1}/2}\,W_{\dt_j/2}=W_{(\dt_j+\dt_{j+1})/2}.
\end{equation}
A circuit of $n$ steps thus consists of $n$ blocks $V$, separated and enclosed
by $n+1$ layers of one-link rotations [Fig.~\ref{fig:circuit}(a)].

\subsection{One-link rotations}
The electric field and the gauge--matter coupling act on the same link and do
not commute. They are not split. Their joint evolution is a rotation of the
link qubit about an axis in the $x$--$z$ plane,
\begin{align}\label{eq:onebody}
e^{is(g\Xt+J\Zt)}&=R_y(\beta)R_z(-2s\Omega)R_y(-\beta),\\
\Omega&=\sqrt{g^2+J^2},\quad\beta=\operatorname{atan2}(g,J),\nonumber
\end{align}
with $R_\alpha(\phi)=\exp(-i\phi\sigma_\alpha/2)$. In the circuit the gates
are applied in the order $R_y(-\beta)$, $R_z(-2s\Omega)$, $R_y(\beta)$.
Equation~\eqref{eq:onebody} is exact for every $s$ and requires no two-qubit
gate. The same rotation is applied to all 63 qubits.

\subsection{Star and plaquette rotations}
A plaquette contributes the rotation $e^{i\theta Z_aZ_bZ_cZ_d}$ with
$\theta=K\dt$ to the block $V_{\dt}$, where $a,b,c,d$ are the four qubits at
the corners of a plaquette face. We label them such that $(a,b)$, $(c,d)$ and
$(b,d)$ are pairs of neighboring qubits [Fig.~\ref{fig:circuit}(c)]. Two
simultaneous CNOT gates, from $a$ to $b$ and from $c$ to $d$, followed by a
CNOT gate from $b$ to $d$, leave the parity of the four qubits on the
qubit $d$. A rotation $R_z(-2\theta)$ of $d$ then applies the phase
$e^{\pm i\theta}$ according to this parity, and the three CNOT gates are
undone in the reverse order. The circuit has six CNOT gates in four layers,
all of them on couplers of the face.

A star contributes $e^{i\theta X_aX_bX_cX_d}$ with $\theta=h\eta_v\dt$. It is
the same circuit, enclosed by Hadamard gates on the four qubits. The static
charges enter only here: the sign $\eta_v=-1$ of a source reverses the
rotation angle of its star. At a boundary vertex with two links the rotation
$e^{i\theta X_aX_b}$ requires one CNOT gate before and one after the
rotation $R_z(-2\theta)$, and at the two vertices with a single link the
star rotation $e^{i\theta X}$ is a single-qubit gate.

\subsection{Parallel execution and gate count}
Rotations with disjoint supports are executed simultaneously. Every link
belongs to two stars, those of its two end vertices, and to at most two
plaquettes, so that at least two rounds of star rotations and two rounds of
plaquette rotations are needed. Two rounds of each also suffice. Neighboring
vertices of the gauge lattice have opposite parity of $x+y$, and the stars of
vertices with the same parity share no link. Likewise the plaquettes divide
into two checkerboard classes without common links. On the block of qubits
these classes take a simple form, shown in Fig.~\ref{fig:circuit}(d). The
faces with the corners $(r,c)$, $(r+1,c)$, $(r,c+1)$ and $(r+1,c+1)$ at fixed
$c$ form a strip, in which stars and plaquettes alternate. The two classes of
stars are the stars in the strips with even $c$ and those in the strips with
odd $c$, and the same holds for the plaquettes. The boundary stars are
assigned according to the parity of their vertex.

The block $V_{\dt}$ is therefore executed as four sub-blocks
[Fig.~\ref{fig:circuit}(b)]. Their order is immaterial, because all the
rotations commute. Every qubit belongs to exactly one star of each class.
The Hadamard gates of all star rotations therefore combine into one layer on
all 63 qubits before the two star sub-blocks and one layer after them. Each
sub-block has four layers of CNOT gates, within which the shorter circuits of
the boundary stars fit, so that one Strang step has
\begin{equation}\label{eq:depth}
 d_{\rm CNOT}=4\times4=16
\end{equation}
logical CNOT layers, independently of the size of the block. The number of
CNOT gates per step is
\begin{equation}\label{eq:gates}
 N_{\rm CNOT}=24\times6+14\times2+24\times6=316,
\end{equation}
from the 24 bulk stars, the 14 two-link stars and the 24 plaquettes. Each star
sub-block contains 86 and each plaquette sub-block 72 of these gates. A
circuit of $n$ steps has $16n$ layers and $316n$ CNOT gates. Its depth grows
with the number of steps only, whereas the gate count per step is
proportional to the number of links.

The initial state is a product state in the $X$ basis
(Sec.~\ref{sec:observables}), and all the observables that we report are
products of $X$ operators. After the last step a layer of Hadamard gates and
a measurement of all qubits in the computational basis therefore yield every
observable from the same bit strings.

\subsection{Time steps of the experiment}\label{sec:timegrid}
We measure energies in units of $h$ and times in units of $h^{-1}$, and set
$J=0.25$ and $K=1$. The electric coupling takes the values $g=0$, $0.5$, $2$
and $4$. The error terms of the product formula grow with $g$ through the
commutator of the electric field with the plaquette terms, and the step is
halved for the two larger couplings. Table~\ref{tab:scan} lists the
schedules. All of them end at $T=1.2375$ with a final step of
$\dt=0.0375$. The observables are measured after every step, with a separate
circuit for each number of steps $k=0,\dots,n$, which gives 10 time points
for $g=0$ and $0.5$ and 18 time points for $g=2$ and $4$. The longest
circuits contain 2{,}844 and 5{,}372 CNOT gates, respectively.

This schedule was selected from product-formula checks on small systems
before the analysis of the experimental data. The classical reference of
Sec.~\ref{sec:classical} evolves the same circuits, so that its comparison
with the experiment is independent of the product-formula error. The
deviation of the circuit from the continuous time evolution is a separate
question and is not addressed by that comparison.

As a check, we used a $5\times3$ medial block (15 links), with a straight
three-link string between static charges and the same four couplings. At
$T=1.2375$ the largest absolute difference from continuous-time
state-vector evolution was $2.1\times10^{-3}$ across the interior matter,
endpoint matter and mean path flux. This check quantifies the error on
the smaller block.

\begin{table}[b]
\caption{Schedules of the product formula, with $J=0.25$ and $h=K=1$. Each
schedule consists of equal steps $\dt$ and a final step of $0.0375$, and ends
at $T=1.2375$ after $n$ steps in total. The last two columns give the number
of CNOT layers and of CNOT gates of the longest circuit, from
Eqs.~\eqref{eq:depth} and~\eqref{eq:gates}.}\label{tab:scan}
\begin{ruledtabular}
\begin{tabular}{cccccc}
$g$ & $\dt$ & steps of $\dt$ & $n$ & layers & gates\\\hline
$0,\ 0.5$ & $0.15$ & 8 & 9 & 144 & 2844\\
$2,\ 4$ & $0.075$ & 16 & 17 & 272 & 5372
\end{tabular}
\end{ruledtabular}
\end{table}

\section{Initial state and observables}\label{sec:observables}
The experiment is a quench. The system is prepared in an electric string
that joins two static charges and contains no dynamical matter, and is then
evolved with the circuit of Sec.~\ref{sec:strang}. All observables reported
here are obtained from a single measurement setting, the $X$ basis, which
records the electric flux on every link.

\subsection{Static charges and initial string}
We place two static charges on the vertices $(4,3)$ and $(4,-4)$, the
boundary vertices at the top and at the bottom tip of the gauge lattice
[Fig.~\ref{fig:nighthawk}(a)]. The sector is thus defined by $\eta_v=-1$ at
these two vertices and $\eta_v=+1$ at the other 38. The initial state is the
electric eigenstate in which the two charges are joined by the shortest
string. The string $\gamma_0$ consists of the seven links of the straight
line $x=4$. On the block of qubits these are the qubits with $r+c=7$, which
lie on a diagonal [Fig.~\ref{fig:nighthawk}(b)],
\begin{equation}\label{eq:initialstring}
 \gamma_0=\{13,19,25,31,37,43,49\}.
\end{equation}
The links of $\gamma_0$ carry electric flux, $\Xt_\ell=-1$, and all other
links are empty, $\Xt_\ell=+1$,
\begin{equation}\label{eq:psi0}
 \ket{\psi_0}=\bigotimes_{q\in\gamma_0}\ket{-}_q
 \bigotimes_{q\notin\gamma_0}\ket{+}_q ,
\end{equation}
where $\ket{\pm}$ are the eigenstates of $X$. Each of the six vertices in the
interior of the string has two occupied links and therefore $A_v=+1$. The
two end vertices have one occupied link, $A_v=-1=\eta_v$, and all remaining
vertices have none. According to Eq.~\eqref{eq:occupations} the dynamical
matter occupation vanishes at every vertex, $n_v=0$. The state contains the
two static charges and the string between them, and nothing else.

The state $\ket{\psi_0}$ is an eigenstate of the Hamiltonian at $J=K=0$, in
which the electric flux and the matter occupation are both conserved. The
quench consists in evolving it with $J=0.25$ and $K=1$. The gauge--matter
coupling $J$ then creates and moves dynamical charges, and the plaquette
coupling $K$ moves the string in the transverse direction. The initial state
is not the ground state of its sector. The electric energy of the string is
$14g$, whereas two dynamical charges that screen the sources cost $4h$, so
that already at $J=K=0$ the unbroken string is a state of lowest energy
only for $g<2h/7$.

The lattice, the sector and the initial state are invariant under the
rotation by $180^\circ$ about the center of the string,
\begin{equation}\label{eq:c2}
 \mathcal R:\quad (x,y)\mapsto(8-x,-1-y),\qquad q\mapsto62-q ,
\end{equation}
which maps the qubit $(r,c)$ to $(8-r,6-c)$, exchanges the two static
charges and leaves the central link $q=31$ in place. The circuit of
Sec.~\ref{sec:strang} is invariant as well, so that
$\avg{O}=\avg{\mathcal RO\mathcal R^\dagger}$ holds at all times in the
absence of noise. The 63 links form 32 orbits under $\mathcal R$, namely 31
pairs and the central link, and the 40 vertices form 20 pairs. This symmetry
is used in the noise mitigation of Sec.~\ref{sec:odr}.

\subsection{State preparation}
The state~\eqref{eq:psi0} is a product state and is prepared from
$\ket{0}^{\otimes63}$ with single-qubit gates only, for example by a
Hadamard gate on every qubit followed by a $Z$ gate on the seven qubits of
$\gamma_0$. The static charges require no preparation. They enter the
experiment in two places only: through the sign of the rotation angle of the
two source stars in the block $V_{\dt}$ (Sec.~\ref{sec:strang}), and through
the sign $\eta_v$ in the evaluation of the matter occupation at the two
sources.

\subsection{Measurement and observables}
After the last step of the circuit every qubit is measured in the $X$ basis.
A shot returns a bit string $\bm b=(b_0,\dots,b_{62})$, in which $b_q=1$
denotes the outcome $X_q=-1$. The bit string is the electric-flux
configuration, and the matter configuration follows from Gauss's law, shot
by shot,
\begin{equation}\label{eq:readout}
 n_\ell=b_{q(\ell)},\qquad
 n_v=\frac12\Big[1-\eta_v(-1)^{\sum_{q\in s(v)}b_q}\Big],
\end{equation}
where $s(v)$ is the star support of the vertex $v$. Every shot is therefore
a joint snapshot of the gauge field and of the matter, and all the
observables below are obtained from the same data.

The local observables are the 63 link expectation values $\avg{\Xt_\ell}$
and the 40 star expectation values $\avg{A_v}$, which determine
$\avg{n_\ell}$ and $\avg{n_v}$ through Eq.~\eqref{eq:occupations}. As Pauli
operators they have weight four for the 24 bulk stars, weight two for the 14
boundary stars and weight one for the links and for the two single-link
stars. After the symmetry partners of Eq.~\eqref{eq:c2} are identified,
there are 32 link observables and 20 star observables, that is 52 local
observables at every time point. The star operator of each of the two
single-link vertices coincides with the link operator of its corner qubit,
so that one of the 20 star observables repeats one of the 32 link
observables. We keep it in both families. The noise mitigation of
Sec.~\ref{sec:odr} is applied to each of them separately.

From the local occupations we form averages over regions that are defined by
the initial state. Let $V(\gamma_0)=\{(4,y):-4\le y\le3\}$ be the eight
vertices of the initial string, $\partial\gamma_0=\{(4,3),(4,-4)\}$ the two
sources and $\gamma_0^\circ=V(\gamma_0)\setminus\partial\gamma_0$ the six
interior vertices. We consider
\begin{equation}\label{eq:regions}
 \begin{aligned}
 \bar n_{\rm int}&=\frac16\sum_{v\in\gamma_0^\circ}\avg{n_v},\qquad
 \bar n_{\rm end}=\frac12\sum_{v\in\partial\gamma_0}\avg{n_v},\\
 \bar n_{\gamma}&=\frac17\sum_{\ell\in\gamma_0}\avg{n_\ell},\qquad
 \bar n_{\rm out}=\frac1{32}\sum_{v\notin V(\gamma_0)}\avg{n_v}.
\end{aligned}
\end{equation}
These quantities probe different processes. The plaquette operators commute
with all star operators, so that the plaquette coupling alone creates no
matter, and every matter signal originates from the gauge--matter coupling
$J$. The interior occupation $\bar n_{\rm int}$ measures the density of
dynamical charges on the initial path. Its enhancement near resonance probes
pair creation there. The occupation $\bar n_{\rm end}$ is the mean probability
of finding a dynamical charge on a static source. The two charges then cancel
locally in Gauss's law. The occupation
$\bar n_{\rm out}$ of the 32 vertices away from the string serves as a
reference for matter that is created independently of the string. The flux
$\bar n_\gamma$ on the initial path starts from one. It decreases when the
string breaks, but also when the plaquette coupling moves an unbroken string
away from its initial path. A decrease of $\bar n_\gamma$ is therefore not by
itself a signature of string breaking, which requires the matter and the
flux observables together.

We also record the probability that the initial path is fully occupied,
\begin{equation}\label{eq:projector}
 P_{\gamma_0}=\Big\langle\prod_{\ell\in\gamma_0}n_\ell\Big\rangle ,
\end{equation}
which is the fraction of shots with $b_q=1$ on all seven qubits of
$\gamma_0$. Unlike the local observables it is a projector on seven qubits,
and a single error on any of them removes a shot from it. We report
$P_{\gamma_0}$ without noise mitigation (Appendix~\ref{app:odr-diag}).

\subsection{Expected signal}\label{sec:expected}

An isolated link gives an estimate of the size and time dependence of the
matter signal. For this estimate we set $K=0$ and allow only that link to
flip. Acting on $\ket{\psi_0}$, the operator $\Zt_\ell$ flips
the flux on the link $\ell$ and creates a charge at each of its two ends.
With respect to the energies at $J=K=0$ this costs
\begin{equation}\label{eq:deltaE}
 \Delta E_-=4h-2g,\qquad \Delta E_+=4h+2g,
\end{equation}
for a link of the string, whose flux is removed, and for an empty link,
respectively. In this two-state subspace the coupling is $J$ and the
pair-creation probability is
\begin{equation}\label{eq:pairprob}
 P_\pm(t)=\frac{4J^2}{\Delta E_\pm^2+4J^2}\,
 \sin^2\!\Big(\tfrac12\sqrt{\Delta E_\pm^2+4J^2}\;t\Big).
\end{equation}
For weak hopping the distinct one-flip final states are orthogonal. Their
probabilities therefore add at leading order in $J$ for a vertex shared by
several links. An interior vertex of the string has two links on the string and
two empty links, and a source vertex has one of each, which gives
\begin{equation}\label{eq:estimate}
 \bar n_{\rm int}\simeq2P_-+2P_+,\qquad
 \bar n_{\rm end}\simeq P_-+P_+ .
\end{equation}
Pair creation on the string is resonant at $g=2h$, where $\Delta E_-=0$ and
$P_-=\sin^2(Jt)$ can reach one in the isolated-link problem. For
$J=0.25$ this gives $P_-\simeq0.09$ at the final time $T=1.2375$. Away from
the resonance the oscillation frequency approaches $|\Delta E_-|$ for
$|J|\ll|\Delta E_-|$, and $P_-$ does
not exceed $4J^2/\Delta E_-^2$, which is $0.03$ for $g=0.5$ and $0.016$ for
$g=0$ and $g=4$. The experiment thus compares one resonant coupling with
three couplings at which the same observable is expected to remain several
times smaller.

Equation~\eqref{eq:estimate} neglects the processes of higher order in $J$,
among them the motion of the charges after their creation, and the
plaquette coupling. We use it to interpret the measured trends and not as a
quantitative reference, which is provided by the classical simulation of
Sec.~\ref{sec:classical}. The enhancement of $\bar n_{\rm int}$ near resonance is a local signature of pair creation. Establishing that the string separates would also require correlating the positions of the charges with the loss of flux between them. This is done in Sec.~\ref{sec:35}.

\section{Results on 63 qubits}\label{sec:results}
We present the mitigated local observables for the four couplings and compare
them with a classical simulation of the same circuits. The mitigation
protocol, its acceptance statistics and further diagnostics are documented
in Appendix~\ref{app:odr}.

\subsection{Data, noise mitigation and classical reference}\label{sec:odr}
The experiment comprises 4,992 circuit executions with 4,440,064 shots in
total. They were acquired on \texttt{ibm\_phoenix} in eight complete
repetitions of a block of 624 circuits. A block contains the circuits for
all couplings and time points of Table~\ref{tab:scan}, measured in the $X$
basis and in the $Z$ basis, together with the reference circuits of the
mitigation. All observables of this paper are obtained from the $X$-basis
data. The $Z$-basis data, which give the expectation values of the
plaquette operators $B_p$ and of the link operators $\Zt_\ell$, are not
analyzed here.

The link-only register offers no check operator, and no shots are discarded.
Instead, every local expectation value is corrected for the loss of signal
with operator decoherence
renormalization (ODR)~\cite{Farrell2024PRXQ,Farrell2024PRD}, in the
symmetry-aware form of the companion paper~\cite{BasuLoopString2026}. For each local
Pauli observable $O$ the response of the processor is measured with echo
circuits, in which a forward evolution is followed by its inverse, so that
the ideal outcome is known. The echoes act on the same qubits and match the even circuit depths directly.
At odd depths, including the final shortened step, the gain and offset are
interpolated between the two neighboring even depths. An affine response,
$\avg{O}_{\rm meas}=a_O\avg{O}_{\rm ideal}+b_O$, is fitted to them, jointly
for the two observables that are related by the symmetry~\eqref{eq:c2}, and
is inverted for the physics circuit. We refer to one observable at one time
and one coupling as a channel. A channel is accepted only if its calibration
passes criteria on the size and the significance of the gain $a_O$ and on the
predictive accuracy of the fit [Eq.~\eqref{eq:odrchecks}]. These criteria
were fixed before the data were compared with any classical result and were
not changed afterwards. Rejected channels are not reported, and a regional
average of Eq.~\eqref{eq:regions} is reported only when all of its
constituents are accepted. Mitigated values are not constrained to the
physical range. We quote two uncertainties. The statistical envelope is the
union of two $95\%$ bootstrap intervals and is shown as error bars in the
figures. The diagnostic envelope is the statistical envelope widened, in
quadrature on each side, by a sensitivity indicator $s$
[Eq.~\eqref{eq:diagenv}]. The indicator measures by how much the mitigated
value changes when four choices of the calibration procedure are varied, and
it does not use the classical reference. This envelope is shown as a shaded
band in the figures of the matter occupations.

\label{sec:classical}For the full time series our classical reference is Pauli propagation~\cite{Rudolph2025,Begusic2024} of the same circuits. Each
observable is evolved through the circuit in the Heisenberg picture, in which
its support remains inside a light cone~\cite{LiebRobinson1972}, and the
operator is truncated to at most 20,000 or 80,000 Pauli terms. We denote the
two results by PP20k and PP80k. Agreement between the two budgets is used as
a flag for the stability of the reference. Because the experiment and the reference implement identical
circuits, their difference contains hardware noise, bias of the mitigation
and truncation error of the reference, but no product-formula error. The
link-only reduction and the circuits were validated independently on small
systems (Appendix~\ref{app:isometry}) and through the 12- and 31-link benchmarks in
Appendix~\ref{app:exact31}.

\subsection{Recovery of local observables}
With 52 local observables at each of the 10 or 18 time points, the four
couplings give 2,912 channels. Of these, 1,783 are accepted, a fraction of
$61.2\%$ that varies between $58\%$ and $65\%$ with the coupling
(Table~\ref{tab:accept}).

To quantify the effect of the mitigation we compare the unmitigated and the
mitigated expectation values with PP80k on those accepted channels for which
the two budgets of the reference agree, 947 link channels and 655 star
channels (Fig.~\ref{fig:odrmae}). For the star operators the mean absolute
deviation from the reference decreases from $0.40$, $0.41$, $0.53$ and
$0.56$ without mitigation to $0.014$, $0.020$, $0.023$ and $0.031$ for
$g=0$, $0.5$, $2$ and $4$. The unmitigated deviation is large because the
ideal star expectation values are close to $\pm1$ and are strongly
attenuated by the noise of circuits with up to several thousand two-qubit
gates. For the single-link operators the deviation decreases from $0.086$,
$0.26$ and $0.30$ to $0.045$, $0.030$ and $0.036$ for $g=0.5$, $2$ and $4$,
but only from $0.14$ to $0.10$ for $g=0$. Where the calibration is accepted,
the mitigated four-link observables thus agree with the reference to a few
percent.

\begin{table}[b]
\caption{Acceptance of the local channels under the mitigation criteria, and
mean absolute deviation (MAD) of the mitigated Pauli expectation values from
PP80k for links and stars. The deviations are evaluated on the accepted
channels for which PP20k and PP80k agree.}\label{tab:accept}
\begin{ruledtabular}
\begin{tabular}{cccccc}
$g$ & accepted & total & fraction & MAD links & MAD stars\\\hline
0 & 334 & 520 & 0.642 & 0.103 & 0.014\\
0.5 & 340 & 520 & 0.654 & 0.045 & 0.020\\
2 & 564 & 936 & 0.603 & 0.030 & 0.023\\
4 & 545 & 936 & 0.582 & 0.036 & 0.031\\\hline
all & 1783 & 2912 & 0.612 & &
\end{tabular}
\end{ruledtabular}
\end{table}

The outcome of the acceptance tests for every observable and time point is
shown in Fig.~\ref{fig:acceptmap}, and the rejected channels are discussed in
Appendix~\ref{app:limits}. The results below are restricted to
regional averages whose constituents are all accepted.

\begin{figure*}[t]
\centering
\includegraphics[width=\textwidth]{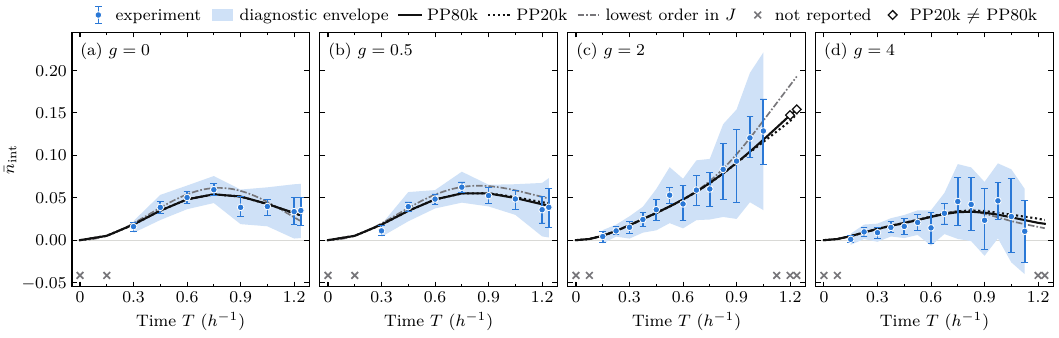}
\caption{Dynamical matter occupation $\bar n_{\rm int}$ of the six interior
vertices of the initial string as a function of time, for the four values of
the electric coupling $g$. Circles are the mitigated experimental values.
Their error bars are the statistical envelope, and the shaded band is the
diagnostic envelope. The solid and dotted lines are the classical references PP80k and
PP20k for the same circuits, and the dash-dotted line is the isolated-link
estimate of Eq.~\eqref{eq:estimate}. Crosses at the bottom mark time points
at which the average is not reported because a constituent channel is
rejected. Diamonds mark time points at which PP20k and PP80k disagree for a
constituent channel.}\label{fig:intmatter}
\end{figure*}

\subsection{Pair creation on the string}
Figure~\ref{fig:intmatter} shows the dynamical matter occupation
$\bar n_{\rm int}$ of the six interior vertices of the string. For the three
couplings away from the resonance it remains small. At $g=0$ and $g=0.5$ it
rises to $0.06$ at $T=0.75$ and decreases again, as expected for the
off-resonant pair probability of Eq.~\eqref{eq:pairprob}, and at $g=4$ it
stays below $0.05$. At the resonance, $g=2$, the occupation grows steadily
over the whole window in which it is available. At $T=1.05$ we obtain
\begin{equation}\label{eq:mainpoint}
 \bar n_{\rm int}=0.1285,\qquad I_{95}^{\rm stat}=[0.0892,\,0.1663],
\end{equation}
which is to be compared with $0.1157$ from PP20k and $0.1182$ from PP80k.
The isolated-link estimate of Eq.~\eqref{eq:estimate}, the dash-dotted line
in Fig.~\ref{fig:intmatter}, gives $0.14$ at this time. The occupation at
the resonance is $2.6$ to $4.6$ times larger than at the three other
couplings at the same time, where it lies between $0.028$ and $0.049$. The
mitigated data follow the classical reference at all four couplings: PP80k
lies inside the statistical envelope at 40 of the 43 accepted time points
and inside the diagnostic envelope at all of them. The larger uncertainties
at $g=2$ and $g=4$ reflect the deeper circuits.

The full interior average is available at 8 of 10 time points for $g=0$ and
$0.5$, at 13 of 18 for $g=2$ and at 14 of 18 for $g=4$. It is missing at
$T=0$ and after the first step for all couplings, and at the last three
($g=2$) and the last two ($g=4$) time points, because the calibration of at
least one of the three star orbits involved is rejected there. The points at
$g=2$ beyond $T=1.05$, where the reference continues to rise to $0.154$,
are therefore not covered by the experiment.

These data show that dynamical charges are created on the string, and that
this process is resonantly enhanced at $g=2h$. This is the local mechanism
of string breaking. Whether the string separates into disconnected pieces is
the subject of Sec.~\ref{sec:35}.

\subsection{Screening of the static charges}
\begin{figure*}[t]
\centering
\includegraphics[width=\textwidth]{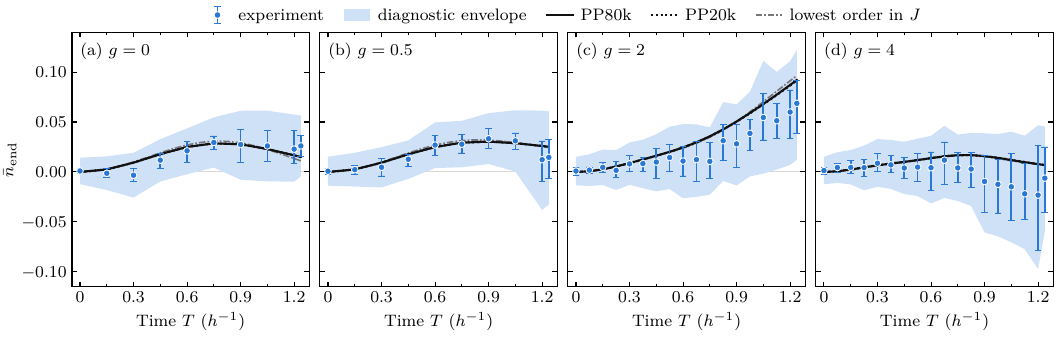}
\caption{Dynamical matter occupation $\bar n_{\rm end}$ at the two static
charges as a function of time. Symbols, error bars, band and lines as in
Fig.~\ref{fig:intmatter}, with the lowest-order estimate of
Eq.~\eqref{eq:estimate} for $\bar n_{\rm end}$. All time points are
accepted, and PP20k and PP80k agree throughout.}\label{fig:endmatter}
\end{figure*}

The occupation $\bar n_{\rm end}$ of the two source vertices is accepted at
all 56 time points of the four scans (Fig.~\ref{fig:endmatter}). It measures
the probability that a dynamical charge sits on a static charge and screens
it. Away from the resonance it does not exceed $0.033$. At the resonance it
remains near $0.01$ up to $T=0.75$ and then grows to $0.069$ at the final
time (Table~\ref{tab:endpoint}). At $T=1.05$ it is $0.055$, which is $0.42$
of the interior occupation at the same time, whereas
Eq.~\eqref{eq:estimate} gives one half for a vertex with a single string
link.

The agreement with the reference is less close than for the interior. PP80k
lies inside the statistical envelope at 46 of the 56 time points and inside
the diagnostic envelope at all of them. At $g=2$ the mitigated values lie
below PP80k at every time from $T=0.225$ onwards, by up to $0.027$, and
PP80k is outside the statistical envelope at 6 of the 18 time points. The
delay is most visible at $T=0.75$, where the reference has reached $0.036$.
At the final time PP80k, $0.0920$, is just above the statistical interval
$[0.0388,0.0914]$ and inside the diagnostic envelope $[0.0121,0.1218]$. At
$g=0$ the final reference value, $0.0150$, is just below the statistical
interval. At $g=4$ the mitigated values are negative from $T=0.9$ onwards,
down to $-0.023$, and remain consistent with zero within the statistical
envelope. We conclude that the experiment resolves the onset of screening
at the resonance, at about three quarters of the size predicted by the
reference at the final time.

\begin{table}[b]
\caption{Dynamical matter occupation $\bar n_{\rm end}$ at the two static
charges at the final time $T=1.2375$: mitigated experimental value with its
statistical $95\%$ interval, classical reference, and isolated-link estimate
of Eq.~\eqref{eq:estimate}. Negative mitigated values are not
clipped.}\label{tab:endpoint}
\begin{ruledtabular}
\begin{tabular}{ccccc}
$g$ & experiment & interval & PP80k & Eq.~\eqref{eq:estimate}\\\hline
0 & $0.0261$ & $[0.0157,0.0365]$ & 0.0150 & 0.0112\\
0.5 & $0.0146$ & $[-0.0061,0.0328]$ & 0.0252 & 0.0245\\
2 & $0.0687$ & $[0.0388,0.0914]$ & 0.0920 & 0.0964\\
4 & $-0.0062$ & $[-0.0406,0.0250]$ & 0.0069 & 0.0070
\end{tabular}
\end{ruledtabular}
\end{table}

\subsection{Electric flux and transverse motion of the string}
\begin{figure*}[t]
\centering
\includegraphics[width=\textwidth]{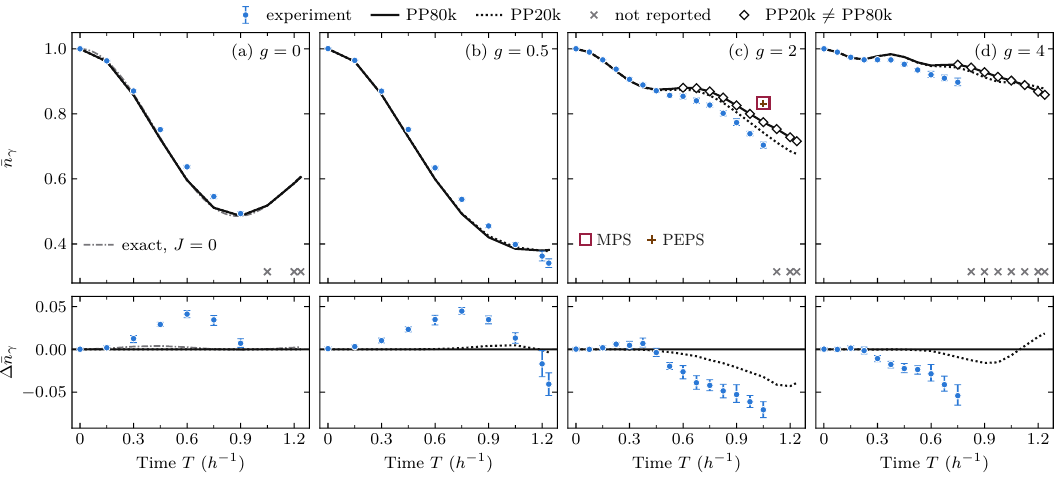}
\caption{Electric flux on the seven links of the initial path as a function
of time. Upper panels: the flux $\bar n_\gamma$. Lower panels: its
difference $\Delta\bar n_\gamma$ from PP80k. Circles are the mitigated
experimental values, and their error bars the statistical envelope, which
is smaller than the symbols in most of the upper panels. The solid and dotted lines are PP80k and
PP20k, and the dash-dotted line for $g=0$ is the exact result at $J=0$,
Eq.~\eqref{eq:fluxg0}. Crosses mark time points at which the average is not
reported, and diamonds time points at which PP20k and PP80k disagree for a
constituent channel. In the upper part of panel (c), the open square (MPS)
and the upright plus (PEPS) overlap at $T=1.05$.}\label{fig:stringflux}
\end{figure*}

The flux $\bar n_\gamma$ on the seven links of the initial path
(Fig.~\ref{fig:stringflux}) separates the couplings into two groups. At
$g=0$ and $g=0.5$ it decays rapidly, to $0.49$ at $T=0.9$ for $g=0$ and to
$0.34$ at the final time for $g=0.5$, although little matter is
created at these couplings. The size of this loss distinguishes the effect
of the plaquette term from that of hopping alone. If $K=0$, only the
one-link term of strength $J$ connects the occupied and empty sectors of
link $\ell$. For its occupation $p_\ell$ this gives
$|\dot p_\ell|\le 2|J|\sqrt{p_\ell(1-p_\ell)}$ by Cauchy--Schwarz.
An initially occupied link therefore has $p_\ell(T)\ge\cos^2(|J|T)$ for
$|J|T\le\pi/2$. The same bound holds for our split circuit at $K=0$,
since the star rotations preserve $p_\ell$ and the one-link
rotations have total duration $T$. At $T=0.9$ this lower bound is $0.950$,
well above the observed $0.49$ at $g=0$.

In the complementary limit $g=J=0$ the plaquette-driven motion can be
followed exactly. A link that belongs to $m_\ell$ plaquettes then has
$\avg{n_\ell(t)}=\tfrac12[1+\cos^{m_\ell}(2Kt)]$, and with $m_\ell=2$ for
the five central links of the string and $m_\ell=1$ for the two outer ones,
\begin{equation}\label{eq:fluxg0}
 \bar n_\gamma(t)=\frac{5}{14}\big(1+\cos^2(2Kt)\big)
 +\frac17\big(1+\cos(2Kt)\big)
\end{equation}
for $g=J=0$.
This expression has its first minimum, $17/35\simeq0.486$, at
$KT=\tfrac12\arccos(-1/5)\simeq0.886$. The PP80k reference at the
experimental $J=0.25$ follows the $J=0$ curve to within $0.004$, and the experimental
data reproduce the decay [Fig.~\ref{fig:stringflux}(a)]. At $g=2$ and $g=4$
the flux remains above $0.70$ and $0.89$, respectively, over the accepted
time points. A plaquette move lengthens the string by two links and costs
the electric energy $4g$ when it acts on one link of the initial straight
string. The higher path occupation at large $g$ is consistent with this
suppression of transverse motion.

The lower panels of Fig.~\ref{fig:stringflux} show the
difference from PP80k. At $g=2$ and $T=1.05$, the last accepted time point,
\begin{equation}\label{eq:fluxpoint}
 \bar n_\gamma=0.7040,\qquad I_{95}^{\rm stat}=[0.6948,\,0.7135],
\end{equation}
whereas PP20k gives $0.7425$ and PP80k $0.7746$. For the same circuit,
a matrix-product state (MPS) gives $0.8332$ and a projected entangled-pair
state (PEPS) gives $0.8318$ [Fig.~\ref{fig:stringflux}(c) and
Appendix~\ref{app:odr-classical}]. The comparison of the mitigated flux with
these references is analyzed in Appendix~\ref{app:limits}. The
flux average is not available at the last three time points for $g=0$ and
$g=2$ and at the last seven for $g=4$.

The probability $P_{\gamma_0}$ that all seven links of the initial path are
occupied, Eq.~\eqref{eq:projector}, is shown without mitigation in
Appendix~\ref{app:odr}. It falls from $0.94$ at $T=0$ to between $0.003$
and $0.023$ at the final time. A measurement that separates the breaking of
the string from its motion is presented in Sec.~\ref{sec:35}.

\section{Charge pairs and string breaking on 35 qubits}\label{sec:35}
The observables of Sec.~\ref{sec:results} are expectation values of single
links and of single stars. They show that charges are created on the string
at the resonance and that flux leaves its initial path, but they are separate
averages. To establish that the string breaks, the charges and the flux have
to be resolved in the same shot. This requires joint probabilities of several
stars and links, that is, products of up to seven Pauli operators. We measure
them in a second experiment, on a smaller block of the same processor and
with a larger hopping.

\subsection{Lattice, circuit and parameters}\label{sec:lattice35}
\begin{figure}[tbp]
\centering
\includegraphics[width=\columnwidth]{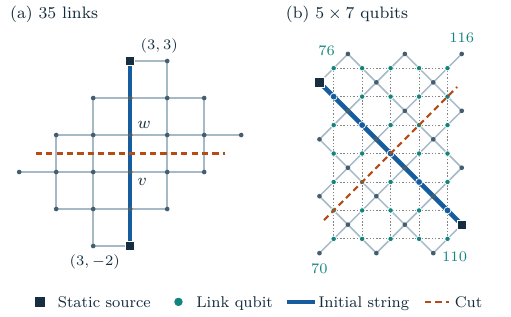}
\caption{Lattice of the second experiment. (a) The gauge lattice with 35
links, 24 matter vertices and 12 plaquettes. Squares mark the static charges
at $(3,3)$ and $(3,-2)$, the thick line is the initial string of five links,
and the dashed line is the transverse cut between the vertices $v=(3,0)$ and
$w=(3,1)$. (b) The same lattice on the block of $5\times7$ qubits. Dotted
lines are the couplers of the processor, and every link passes through one
qubit. The numbers are the physical indices of the corner qubits. The qubit
in row $r$ and column $c$ has the physical index $70+10r+c$, where $r$
increases from left to right and $c$ from bottom to
top.}\label{fig:lattice35}
\end{figure}

We use the block of $5\times7$ qubits of \texttt{ibm\_phoenix} whose corner
qubits have the physical indices 70, 76, 110 and 116
(Fig.~\ref{fig:lattice35}). Its qubits are labeled as in
Sec.~\ref{sec:nighthawk}, with $r\in\{0,\dots,4\}$, $c\in\{0,\dots,6\}$ and
$q=7r+c$, and Eq.~\eqref{eq:medialmap} assigns a gauge link to each of them.
The physical index of the qubit $(r,c)$ is $70+10r+c$. The block encodes a
gauge lattice with
\begin{equation}\label{eq:geometrycount35}
 (N_\ell,N_v,N_p)=(35,24,12),
\end{equation}
in which 12 vertices have four links, 10 boundary vertices have two and two
vertices terminate a single link. As on the larger lattice, every star is
retained with its actual support, and only closed plaquettes contribute to
the magnetic term.

The static charges are placed on the boundary vertices $(3,3)$ and $(3,-2)$,
so that $\eta_v=-1$ at these two vertices and $\eta_v=+1$ at the other 22.
The initial state is again the product state~\eqref{eq:psi0}, with the string
on the five links of the line $x=3$,
\begin{equation}\label{eq:initialstring35}
 \gamma_0^{(35)}=\{5,11,17,23,29\},
\end{equation}
which are the physical qubits 75, 84, 93, 102 and 111. Its central link
$\ell$, the qubit $q=17$ on the physical qubit 93, joins the vertices
$v=(3,0)$ and $w=(3,1)$. Both are bulk vertices with four links and carry no
static charge. Four further links cross the lattice between the rows of $v$
and of $w$, so that the flux can pass the central link on either side.

The time evolution uses the circuit of Sec.~\ref{sec:strang} without change.
A step again has 16 layers of two-qubit gates. It contains
$12\times6+10\times2+12\times6=164$ of these gates, from the 12 bulk stars,
the 10 two-link stars and the 12 plaquettes. We set
\begin{equation}\label{eq:params35}
 J=0.60\,h,\qquad K=0.50\,h,\qquad h\dt=0.2625,
\end{equation}
and measure after two and after four steps, at $hT=0.525$ and $hT=1.05$, for
$g/h=0$, $2$ and $4$. The two circuits have 328 and 656 two-qubit gates in 32
and 64 layers. The larger hopping is chosen because the pair of charges has
to be found on one specified link. At the resonance the isolated-link
probability of Eq.~\eqref{eq:pairprob} is $\sin^2(JT)$, which at $hT=1.05$ is
$0.067$ for $J=0.25h$ and $0.347$ for $J=0.60h$. The smaller plaquette
coupling reduces the motion of the string, while all twelve plaquettes remain
active. Compared with four steps on the 63-link lattice the number of
two-qubit gates decreases from 1,264 to 656, and the seven qubits of the two
central stars lie on a region of the processor on which their joint
measurement can be calibrated (Appendix~\ref{app:joint35}).

The classical reference for this experiment is a matrix-product-state (MPS)
simulation of the same circuits, in which the five qubits of a column form
one site (Appendix~\ref{app:sizes}). At the measured couplings the MPS
values of $P_{\rm gap}$ and $P_{\rm cut}$ change by less than $10^{-6}$
between the bond dimensions $\chi=96$ and $128$.

\subsection{Charges on either side of an empty link}\label{sec:joint35}
Let $e_j=1-n_j$ be the projector onto an empty link $j$. We count how often
the flux on the central link $\ell$ is absent and both of its end vertices
carry dynamical charges. Since $\eta_v=\eta_w=1$, the corresponding
probability is
\begin{equation}\label{eq:joint35}
\begin{aligned}
 P_{\rm gap}&=\avg{n_v n_w e_\ell}\\
   &=\tfrac18\avg{(1-A_v)(1-A_w)(1+\Xt_\ell)} .
\end{aligned}
\end{equation}
The initial state has $n_v=n_w=e_\ell=0$. We also measure the
probability of finding an empty link with both vertices neutral,
\begin{equation}\label{eq:neutral}
 D=\avg{(1-n_v)(1-n_w)e_\ell}.
\end{equation}
The remainder $\avg{e_\ell}-D-P_{\rm gap}$ is the probability that
the link is empty and just one of the two vertices is charged.

The stars $A_v$ and $A_w$ share the qubit on $\ell$. It cancels
from $A_v A_w$, leaving six qubits. The last product in
Eq.~\eqref{eq:joint35}, $A_v A_w\Xt_\ell$, acts on seven qubits.
We calibrate each of the seven nontrivial products separately with
reference states evolved at $J=0$, for which the stars are conserved, by
fitting a gain and an offset as in Eq.~\eqref{eq:affine}. We test the
calibration on other
states for which we can calculate the time evolution exactly
(Appendix~\ref{app:joint35}). The data consist of eight blocks with 131,072
shots for every circuit, 7,077,888 shots in total. The intervals quoted below
are pointwise $95\%$ statistical intervals, obtained by resampling the
blocks, the randomizations and the outcomes, with a new calibration fit in
every draw.

One of these tests illustrates the role of the hopping term.
We allow hopping on the six links incident on $v$ or $w$ other
than $\ell$, and then repeat the evolution with hopping also on
$\ell$. In both cases all the plaquette terms are present.
At $g=2h$ and $hT=1.05$, turning on this one hopping term increases
$P_{\rm gap}$ from $0.0159$ to $0.1798$. The measured increase is
$0.1638$ and the exact result for these circuits is $0.1678$.

\begin{figure*}[t]
\centering
\includegraphics[width=\textwidth]{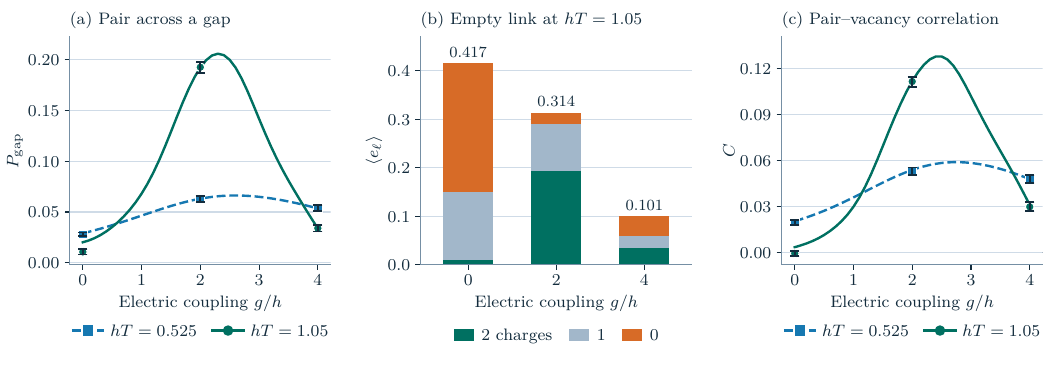}
\caption{Matter and flux at the center of the five-link string.
(a) Probability $P_{\rm gap}$ of finding a pair of charges on the two ends
of an empty link, Eq.~\eqref{eq:joint35}. (b) Probability that the central
link is empty at $hT=1.05$, resolved according to the number of charges at
its two ends. Numbers above the bars give the sums of the three
contributions. (c) Connected correlation of the pair occupation with the
vacancy, Eq.~\eqref{eq:joint35cov}. In (a) and (c) squares and circles are
the mitigated measurements at $g/h=0,2,4$. Whiskers show the pointwise
$95\%$ statistical intervals. Dashed and solid curves join MPS results
at intervals of $0.1$ in $g/h$ with $\chi=96$, for two and four steps,
respectively. The bars in (b) use only the measured data.}
\label{fig:joint35}
\end{figure*}

In the experiment of Fig.~\ref{fig:joint35} the hopping acts on
\emph{all} 35 links. At $g=2h$, $P_{\rm gap}$ grows from $0.0627$
at $hT=0.525$ to $0.1927$ at $hT=1.05$, with the statistical interval
$[0.1874,0.1977]$. At $g=0$ and $4h$ it
decreases over the same time interval, reaching $0.0107$ and $0.0341$,
respectively. The MPS calculation of the same
four steps gives $0.1924$ at $2h$ and $0.0339$ at $4h$. At $g=0$ it gives
$0.0202$, above the measured value. The two control circuits with the
smallest exact values at this setting read low by $0.007$ and $0.013$, within
their tolerance of $0.02$, and the difference is of this size
(Appendix~\ref{app:joint35}).
On repeating the calculation with the same couplings on the 63-link
lattice we obtain $0.1921$ and $0.0339$. The large change with $g$
in this local probability is present on both lattices.
The curves in Fig.~\ref{fig:joint35}(a) also show how the enhancement
develops. At the earlier time the dependence on $g$ is weak over a
broad range. By the fourth step the largest value on the MPS grid
is $0.206$ at $g/h=2.3$. The coupling $g=2h$ of the measurement is thus
close to, but not at, the maximum of the enhancement in this circuit. The
three couplings measured on the
processor distinguish the enhancement at the bare resonance from
the two off-resonant values.

Figure~\ref{fig:joint35}(b) shows how differently an empty link
arises in the two regimes. At $hT=1.05$ the probability of finding
the link empty is $0.417$ at $g=0$ and $0.314$ at $g=2h$. The
contribution $D$ with neither vertex charged falls from $0.267$ to
$0.024$. Among the configurations with an empty central link, the
fraction with a charge on each side,
$P_{\rm gap}/\avg{e_\ell}$, thus rises from about $3\%$ to $61\%$.
The loss of flux alone would put the two couplings in the opposite
order.

One may ask how much of the increase in $P_{\rm gap}$ follows simply
from the larger matter density. At $g=2h$ and $hT=1.05$ we find
$\avg{n_v n_w}=0.2583$ and $\avg{e_\ell}=0.3140$. If the presence
of the pair were independent of the vacancy, their joint probability
would be $0.0811$, less than half of the measured $0.1927$.
We therefore measure the connected correlation between the pair
occupation and the vacancy,
\begin{equation}\label{eq:joint35cov}
 C=\avg{n_v n_w e_\ell}-\avg{n_v n_w}\avg{e_\ell}.
\end{equation}
Figure~\ref{fig:joint35}(c) shows this correlation at both times.
At $g=0$ it falls from $0.0196$ to a value consistent with zero.
At $g=2h$ it more than doubles, from $0.0530$ to $0.1116$ with a
$95\%$ statistical interval $[0.1083,0.1148]$ at the later time.
Thus, at the bare resonance the charges occur preferentially on
opposite sides of a gap in the string.

\begin{figure*}[t]
\centering
\includegraphics[width=\textwidth]{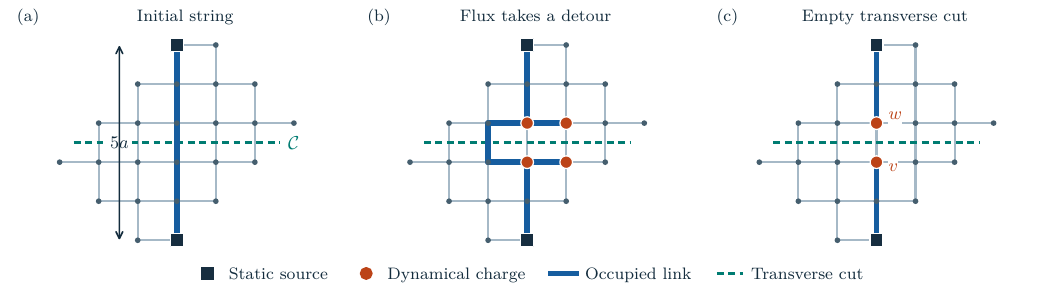}
\caption{When is the string disconnected? (a) A string of length $5a$
joining two static sources, where $a$ is the lattice spacing. The dashed
line crosses the lattice between the vertices $v$ and $w$.
(b),(c) Two states prepared as controls. In both, $v$ and $w$ are charged
and their common link is empty. In (b) an occupied path still joins the
sources. In (c) no flux crosses the dashed line, so that no path of occupied links joins the sources, establishing the topological change of the string configuration.}
\label{fig:cut35}
\end{figure*}

\subsection{What establishes string breaking?}\label{sec:cut35}
The elementary process that breaks a string creates a pair of dynamical
charges and removes one unit of electric flux. Its energy cost is
$\Delta E_-=4h-2g$ [Eq.~\eqref{eq:deltaE}], so that it is resonant at $g=2h$.
In two spatial dimensions the plaquette interaction offers the string a
second possibility. It can move transversely and remain connected. The
quantities measured so far therefore differ in what they establish
(Table~\ref{tab:hierarchy}). The charge density $\avg{n_v}$ shows that matter
is produced, and the vacancy $\avg{e_\ell}$ that flux has left a link.
Neither tells whether the string is broken. The joint probability
$P_{\rm gap}$ comes closer, because the two charges are found at the two ends
of the empty link. It is a strong indication, but it is not yet conclusive.

\begin{table}[tbp]
\caption{What the measured quantities establish. Here $e_j=1-n_j$ projects
onto an empty link, $\ell$ is the central link of the string, $v$ and $w$ are
its end vertices, and $\mathcal C$ is the set of links crossed by the
transverse cut of Fig.~\ref{fig:cut35}.}\label{tab:hierarchy}
\begin{ruledtabular}
\begin{tabular}{lll}
Quantity & Physical content & String breaking\\\hline
$\avg{n_v}$ & charge is produced & not established\\
$\avg{e_\ell}$ & flux has left a link & not established\\
$P_{\rm gap}$, Eq.~\eqref{eq:joint35} & pair across an empty link & indicated\\
$P_{\rm cut}$, Eq.~\eqref{eq:cut35} & pair across an empty cut & established
\end{tabular}
\end{ruledtabular}
\end{table}

Consider Fig.~\ref{fig:cut35}(b). A measurement on $v$, $w$
and $\ell$ counts this state in $P_{\rm gap}$ even though the static
sources are connected. Draw a line across the lattice halfway between
$v$ and $w$. Every path from one source to the other has to cross
this line. If $\mathcal C$ is the set of the five links it crosses,
we can rule out all such paths by requiring every link in $\mathcal C$
to be empty, as in Fig.~\ref{fig:cut35}(c). We retain the condition
on the two charges and consider
\begin{equation}\label{eq:cut35}
 P_{\rm cut}=\avg{n_v n_w\prod_{j\in\mathcal C}e_j}.
\end{equation}
In every configuration counted in $P_{\rm cut}$ the two static charges
therefore lie in different connected components of the set of occupied
links. This holds irrespective of the way the plaquette term has deformed the string. An empty cut is thus a sufficient condition for disconnection, thus confirming the topology change of the string configuration. Its
physical meaning follows from Gauss's law. Let $R$ be the set
of vertices on either side of the cut. In the product of
$1-2n_x=\eta_x A_x$ over $R$, each internal link occurs twice
and cancels, and we get
\begin{equation}\label{eq:halfparity35}
 \prod_{x\in R}(1-2n_x)=-\prod_{j\in\mathcal C}\Xt_j .
\end{equation}
The minus sign arises because each half contains one static charge. If every
link of the cut is empty, the number $N_R$ of dynamical charges in $R$
therefore obeys $(-1)^{N_R}=-1$, and each half contains an odd number of
dynamical charges. Each half of the lattice, with its static source, is then
neutral, and no electric flux joins the two halves. This is the physical
picture of a string that has broken into two separately neutral parts. The
factors $n_v n_w$ specify where two of the charges occur.

The criterion refers
to a single flux configuration at a fixed time. It complements the nonlocal
order parameters that diagnose the screening of charges in the equilibrium
phases of gauge theories with dynamical matter, such as that of Fredenhagen
and Marcu~\cite{FredenhagenMarcu1983,FredenhagenMarcu1986}.

\subsection{A lower bound on the probability of a broken string}\label{sec:bound35}
Every shot records all 35 links. The projector in Eq.~\eqref{eq:cut35},
however, extends over both stars and over the entire cut, and its mitigation
would require the calibration of products of up to eleven Pauli operators. We
therefore bound $P_{\rm cut}$ from below with quantities that we can
calibrate. Besides $P_{\rm gap}$ we measure four two-link correlations,
\begin{equation}\label{eq:qside}
 Q_j=\avg{e_\ell n_j},\qquad j\in\mathcal C,\quad j\ne\ell.
\end{equation}
Each $Q_j$ is the probability that the central link is empty while another
link of the cut carries flux. We then make the most conservative assumption
and count every such occurrence against a break. A configuration that is
counted in $P_{\rm gap}$ but fails the test of an empty cut carries flux on
at least one of the other four links, and therefore contributes at least once
to $\sum_j Q_j$. It follows that
\begin{equation}\label{eq:cutbounds35}
 L\equiv P_{\rm gap}-\sum_{j\in\mathcal C\setminus\{\ell\}}Q_j
 \ \leq\ P_{\rm cut}\ \leq\ P_{\rm gap}.
\end{equation}
The sum also removes configurations that contain no pair, and it removes
configurations with flux on several links more than once. This is why $L$ is
a lower bound and not an estimate of $P_{\rm cut}$. The inequality holds for
every distribution of the electric field. In particular, it makes no
assumption about the statistical independence of the links. The four $Q_j$
require only single-link and two-link expectation values in addition to the
terms in Eq.~\eqref{eq:joint35}.

A second inequality extends the bound. The string can also break at another
link, and the sources can be disconnected while unrelated flux crosses the
chosen cut. If $P_{\rm disc}$ denotes the probability that no path of
occupied links joins the two static charges, then
\begin{equation}\label{eq:twobounds}
 L\ \leq\ P_{\rm cut}\ \leq\ P_{\rm disc}.
\end{equation}
A positive value of $L$ therefore establishes string breaking whatever path
the flux may take. This removes the ambiguity that the transverse motion of
the string introduces in two spatial dimensions. At the same time $L$ is a
conservative estimate of the probability that the string is broken at the
time of the measurement.

We tested the bound on the two configurations of
Fig.~\ref{fig:cut35}(b) and (c), which we prepared and evolved for four steps
with $J=0$ and all plaquettes active. At $g=2h$ the measured
$P_{\rm gap}$ is large in both cases, $0.7761$ and $0.9660$. The lower bound
is $0.8981$ for the empty cut. For the detour it is negative, $-0.0215$, and
therefore trivial. The difference, $0.9195$, agrees with the exact value
$0.9181$.

\subsection{String breaking at the bare resonance}\label{sec:break35}
We repeated the evolution of the initial straight string from
Fig.~\ref{fig:cut35}(a) in an independent experiment, with $J=0.60h$
on every link and $K=0.50h$, in 24 blocks with 393,216 shots for every
circuit and 10,223,616 shots in total. We measured $P_{\rm gap}$ and the four
$Q_j$ in this new sample, at $g=2h$ and at $g=4h$.
Table~\ref{tab:bounds35} gives the results at $hT=1.05$, which are also shown
in Fig.~\ref{fig:cutbounds35}.

\begin{table}[tbp]
\caption{Bounds on the probability $P_{\rm cut}$ of a pair of charges across
an empty cut at $hT=1.05$, from the independent four-step measurement on 35
qubits. The intervals are pointwise $95\%$ statistical intervals. A negative
$L$ leaves zero as the lower bound. The last row is the direct evaluation of
Eq.~\eqref{eq:cut35} with a matrix product state for the same
circuit.}\label{tab:bounds35}
\begin{ruledtabular}
\begin{tabular}{lcc}
 & $g=2h$ & $g=4h$\\\hline
$P_{\rm gap}$ & $0.1909$ & $0.0348$\\
 & $[0.1875,0.1944]$ & $[0.0324,0.0371]$\\
$L$ & $0.1391$ & $-0.0051$\\
 & $[0.1338,0.1448]$ & $[-0.0094,-0.0006]$\\
Range of $P_{\rm cut}$ & $0.1391$ to $0.1909$ & $0$ to $0.0348$\\
$P_{\rm cut}$, MPS & $0.1767$ & $0.0317$
\end{tabular}
\end{ruledtabular}
\end{table}

At the bare resonance $P_{\rm gap}=0.1909$ reproduces the earlier result
$0.1927$, and $C=0.1103$ agrees with $0.1116$ from the first experiment. In
two independent experiments the string is thus found with a gap on its
central link and a dynamical charge on each side of the gap in close to
$20\%$ of the realizations. With $\sum_jQ_j=0.0518$ the lower bound is
\begin{equation}\label{eq:breakres}
 L=0.1909-0.0518=0.1391,\quad I_{95}^{\rm stat}=[0.1338,0.1448].
\end{equation}
Even when every other occupied crossing is counted against a break, the two
charges are found across an empty cut with a probability of at least
$13.9\%$. Relative to the charged gaps this is
\begin{equation}\label{eq:fraction35}
 \frac{L}{P_{\rm gap}}=0.728,\qquad I_{95}^{\rm stat}=[0.705,0.752].
\end{equation}
Of all configurations with a pair of charges across the central gap, at least
$73\%$ are disconnections of the static sources. By
Eq.~\eqref{eq:twobounds}, $13.9\%$ is moreover a conservative estimate of the
minimum probability that the string is broken at this time. The actual
probability can be considerably larger. The MPS evaluation of
Eq.~\eqref{eq:cut35} for the same circuit gives $P_{\rm cut}=0.1767$, which
is $92\%$ of its $P_{\rm gap}$ and lies within the measured bounds, whereas
the bound $L$ evaluated in the MPS amounts to $71\%$.

Away from the resonance the result is different. At $g=4h$ the upper bound
$P_{\rm gap}$ is $0.0348$ and $L$ is negative, so that $P_{\rm cut}$ lies
between zero and $3.5\%$. To compare the two couplings we write
\begin{equation}\label{eq:cutcontrast35}
 \begin{aligned}
 P_{\rm cut}(2h)-P_{\rm cut}(4h)&\geq \Delta_{\rm cut},\\
 \Delta_{\rm cut}&\equiv L(2h)-P_{\rm gap}(4h).
 \end{aligned}
\end{equation}
The measured difference of bounds is
\begin{equation}\label{eq:maincontrast}
 \Delta_{\rm cut}=0.1043,\qquad I_{95}^{\rm stat}=[0.0979,0.1112].
\end{equation}
The lower bound at the resonance thus exceeds the upper bound away from it
by $10.43$ percentage points. The MPS gives $0.1029$ for the same
difference.

The inequality~\eqref{eq:cutbounds35} is exact. Its experimental evaluation
is subject to statistical and mitigation uncertainties. The estimate of the
four $Q_j$ includes a
correction that is referred to a string evolved
without hopping (Appendix~\ref{app:cut35}). Without this correction
$L=0.1009$, which is $53\%$ of $P_{\rm gap}$, and
$\Delta_{\rm cut}=0.0661$. In every variant of the analysis that we examined
the lower bound at the resonance remains positive and above the upper bound
at $g=4h$, although by a smaller margin (Appendix~\ref{app:cutbounds}). The
event is
also visible without any
mitigation. The seven conditions of Eq.~\eqref{eq:cut35} are met in 32,938 of
the 393,216 shots at $g=2h$ and in 13,415 at $g=4h$, that is, in $8.4\%$ and
in $3.4\%$ of them.

The cut was measured at $hT=1.05$. At six steps, $hT=1.575$, the control
circuits no longer pass their tests (Appendix~\ref{app:six}), so that this is
the latest time at which we report the measurement. In the MPS simulation
$P_{\rm cut}$ grows monotonically over the four steps, from $0.018$ after the
first step to $0.056$, $0.118$ and $0.177$, and the finite step does not
produce the effect. With eight and sixteen steps at the same $hT$ the
simulation gives $P_{\rm cut}=0.191$ and $0.193$
(Appendix~\ref{app:sizes}).

At the bare pair-creation resonance we thus find two
charges on opposite sides of a cut across which no electric flux
passes. A transverse displacement of an unbroken string cannot
give this signal. In these configurations no path of flux joins the two
static charges, and each of them is accompanied by an odd number of dynamical
charges on its side of the cut. The string is broken. The 63-qubit
experiment establishes that matter is produced resonantly on the string. The
35-qubit experiment goes further and establishes that this matter
accompanies a loss of the flux connection between the static charges. The
controls and the dependence of the result on the analysis, on the lattice
size and on the time step are given in Appendices~\ref{app:joint35}
and~\ref{app:sizes}.

\section{Conclusions}\label{sec:conclusion}\label{sec:discussion}
We have observed the breaking of an electric string in a digital quantum
simulation of the
$(2+1)$-dimensional $\Ztwo$-Higgs gauge theory on a superconducting
processor, in a formulation in which Gauss's law is solved exactly and every
qubit is a gauge link. On the medial lattice all interactions of the
resulting Hamiltonian act on single qubits or on single faces of a square
grid. A block of 63 qubits of a Nighthawk processor thereby encodes a lattice
of 63 links, 40 matter vertices and 24 plaquettes without ancillas or SWAP
gates, twice the lattice that the same number of qubits holds when the matter
and ancilla registers are kept~\cite{Stelea2026}. One step of the
second-order product formula requires 16 layers of CNOT gates, independently
of the size of the lattice, and the longest circuits comprise 17 steps and
more than five thousand CNOT gates.

The price of this encoding is the absence of any check operator, so that the
results rest entirely on the mitigation of individual observables. With a
symmetry-aware operator decoherence renormalization and acceptance criteria
that were fixed in advance, $61\%$ of the local channels are retained. For
the accepted star channels with a stable classical reference, the mean
absolute deviation is a few $10^{-2}$ when bulk and boundary stars are
pooled. Three physical observations follow. First, dynamical charges are
created in the interior of the string, and this process is resonantly
enhanced at $g=2h$, where the occupation reaches $0.13$ at $T=1.05$ and is
$2.6$ to $4.6$ times larger than at the other couplings at the same time. Second, at the
resonance matter accumulates on the static sources, consistent with partial
screening. Third, the electric flux leaves its initial path rapidly at
weak electric coupling, where the plaquette term moves the string, and
remains concentrated on it at strong coupling. At $g=0$ the observed loss
of path flux exceeds that possible from hopping alone. The matter and flux
measurements thus probe both interactions on the same lattice.

The same encoding gives access to the correlations between charges and flux,
because every shot records both. On 35 qubits we have used this property to
observe the breaking of the string. At the bare pair-creation resonance,
$g=2h$, a five-link string is found at $hT=1.05$ with a gap at its center and
a dynamical charge on each side of the gap with a probability of $19.3\%$,
more than five times its values at $g=0$ and $g=4h$. At $g=0$ most of the
vacancies on the central link have neutral vertices at both ends, whereas at
the resonance most have charges at both ends. The probability of the charged
gap is more than
twice the value obtained by treating the presence of a pair and the absence
of flux as independent events, and it agrees with the classical simulation
of the same circuit. A special feature of two spatial dimensions is that
even these observations together would allow the string to take another
path. By testing for an empty transverse cut we exclude every such path at
once. By Gauss's law the two halves of the lattice are then separately
neutral, which is the configuration of a broken string. We have bounded its
probability from below, counting every other occurrence of flux on the cut
against a break and assuming nothing about the correlations between the
links. In an experiment that is independent of the first one this lower
bound is $13.9\%$ at the bare resonance, at least $73\%$ of the charged gaps,
and it exceeds the upper bound at $g=4h$ by $10.4$ percentage points. Because
the string can also break elsewhere, it is a conservative estimate of the
probability that the string is broken at $hT=1.05$. The 63-qubit experiment
thus shows that matter is produced resonantly on the string, and the 35-qubit
experiment that this matter accompanies a loss of the flux connection between
the static charges. This establishes resonant string breaking in the presence
of transverse fluctuations of the string, by a criterion that does not depend
on the path of the flux.

Three questions now arise. How does the disconnected configuration develop
in time, do the created charges move apart, and do the resulting fragments
persist? The first and the third can be studied by repeating the cut
measurement at later
times. For the second one can measure the occupations at successively
larger separations along the string, with the intervening links
empty. A finer scan of the electric coupling would locate the maximum of the
enhancement, which the simulation of the four-step circuit places at
$g/h=2.3$. On the 63-link lattice most rejected calibrations retain a sufficient
signal, so that a calibration that does not pool the symmetry partners, or a
response model beyond the affine one, may recover a substantial part of the
rejected channels and extend the joint measurements to the longer string. A
coarser time step at the weaker couplings, where the
product-formula error is small, would extend the physical time at fixed
circuit depth. Exactly solvable limits such as
Eq.~\eqref{eq:fluxg0} offer references that do not depend on a classical
truncation and can serve to benchmark such methods.

Finally, the encoding is not tied to the sizes studied here. Because the
depth of a step does not depend on the lattice, the full processor of 120
qubits would encode 120 links, 72 vertices and 49 plaquettes with the same
circuit structure. Whether the link-only encoding or an encoding with
explicit matter and error detection is preferable at a given noise level
cannot be decided from experiments on different lattices. It requires a
comparison on the same lattice, with the same circuit and the same
observables. The lattice of $5\times4$ vertices of Ref.~\cite{Stelea2026},
which occupies 31 qubits in the link-only encoding, is a natural place for
such a comparison.

\emph{Note added.}---While this manuscript was being finalized, a related
experiment was posted on arXiv by Stelea \emph{et al.}~\cite{Stelea2026}. That
work studies electric strings with static and dynamical end points in the
same $\Ztwo$ gauge theory with matter and a plaquette term, on a lattice of
$5\times4$ vertices encoded in 63 superconducting qubits, of which 31
represent the gauge links, 20 the matter sites and 12 are ancillas, and it
uses the local Gauss-law and ancilla checks for error detection. The two
works are complementary. Reference~\cite{Stelea2026} keeps the matter and
ancilla registers and thereby retains local check operators, whereas here the
matter is eliminated, the same number of qubits encodes a lattice of 63 links
and 40 vertices, and the results rely on the mitigation of individual
observables. Appendix~\ref{sec:prior} compares the encodings. In
Appendix~\ref{app:exact31} we reproduce the continuous-time local occupations
in Fig.~A3 of Ref.~\cite{Stelea2026} at all six electric couplings and give
an exact digital benchmark on its 31-link lattice at $g=0$.

\begin{acknowledgments}
The work reported here is performed using the IBM Quantum Credits received by IR and, in part, using the access provided by TCS Research to BITS Pilani.  We acknowledge useful discussions during meetings of the QC4HEP working group.
Research of IR was partially supported by the cross-discipline research fund (C1/23/185) from BITS-Pilani. SR is supported by the collaborative BITS-IISER Tirupati research project (BITSTP/2026/028) from BITS-Pilani.
RB thanks the support of an intramural grant, CDRF C2/24/282, from BITS Pilani, and ANRF India through ANRF/ARG/2025/009241/PS.
E.R. is supported by the Eric \& Wendy Schmidt Fund for Strategic Innovation (grant agreement SIF-2023-004).
Claude Fable 5.2 was used to streamline some of the code.
\end{acknowledgments}

\section*{Data availability}
All the codes and data will be made available upon reasonable request.

\appendix
\section{Equivalence with the gauge-redundant formulation}\label{app:isometry}
The link-only Hamiltonian~\eqref{eq:singlet} is not an approximation of
Eq.~\eqref{eq:redundant}. It is its exact restriction to one sector of
Gauss's law, as we show here.

In the electric basis a state of the sector $G_v=\eta_v$ is fixed by the
eigenvalues $x_\ell=\pm1$ of $\sigma^x_\ell$ on the links, because Gauss's
law then determines the eigenvalue of $\tau^x_v$ at every vertex as
$\eta_v\prod_{\ell\ni v}x_\ell$. The map
\begin{equation}\label{eq:embeddingV}
V_\eta\ket{\bm x}=\ket{\bm x}_{\sigma}\otimes\bigotimes_v
\Big|\tau_v^x=\eta_v\prod_{\ell\ni v}x_\ell\Big\rangle
\end{equation}
is therefore an isometry from the register of $N_\ell$ link qubits onto the
sector, which has the dimension $2^{N_\ell}$, and $V_\eta V_\eta^\dagger$ is
the projector onto the sector. On the image of $V_\eta$ the operator
$\sigma^x_\ell$ acts as $\Xt_\ell$, and $\tau^x_v$ acts as $\eta_vA_v$. The
operator $\tau_v^z\sigma^z_{vw}\tau_w^z$ flips $x_{vw}$ together with the
matter eigenvalues at the two ends of the link. This preserves Gauss's law,
and on the link register it is the flip of $x_{vw}$ alone, that is
$\Zt_{vw}$. Consequently
\begin{equation}\label{eq:isometryproof}
H_{\rm full}V_\eta=V_\eta H_{\rm sing},\qquad
O_{\rm full}V_\eta=V_\eta O_{\rm sing},
\end{equation}
for the Hamiltonian and for every gauge-invariant observable
$O_{\rm full}$ with representative $O_{\rm sing}$ on the link register. It
follows that $e^{-iH_{\rm full}t}V_\eta=V_\eta e^{-iH_{\rm sing}t}$. Spectra,
amplitudes and expectation values within the sector therefore coincide on
any lattice. The same holds for every factor of the product formula of
Sec.~\ref{sec:strang}, and hence for the digital circuit.

We verified Eq.~\eqref{eq:isometryproof} numerically on lattices of
$3\times2$ and $3\times3$ vertices, for sectors with static and with
dynamical charges, where the two formulations agree to $10^{-14}$. The
circuits of Sec.~\ref{sec:strang} were compared with exact time evolution
on small blocks of qubits. These tests verify the operators and the
circuits. They are not an error bound for the dynamics of 63 links.

\section{Relation to earlier experiments}\label{sec:prior}
Equation~\eqref{eq:singlet} is, after a global exchange of the Pauli axes
$X$ and $Z$, the Hamiltonian implemented by Cochran
\emph{et al.}~\cite{Cochran2025}. In their notation
$(J_E,J_M,h_E,\lambda)$ the correspondence is
\begin{align}\label{eq:prior_dictionary}
 (J_E,J_M,h_E,\lambda)&=(h,K,g,J),\\
 X_{\mathrm{Cochran}}&=\Zt,\qquad Z_{\mathrm{Cochran}}=\Xt.\nonumber
\end{align}
The link-only representation is therefore established, and we do not claim
it as new. What differs between the existing experiments is the allocation
of the register, summarized in Table~\ref{tab:related_experiments}.
Reference~\cite{Cochran2025} assigns one qubit to each of 17 links and uses
18 ancillas to mediate the multi-link interactions. Gyawali
\emph{et al.}~\cite{Gyawali2026} keep 32 additional qubits that carry the
gauge-sector information, which is needed for coherent superpositions of
sectors, and simulate a Hamiltonian without a magnetic term. Cobos
\emph{et al.}~\cite{Cobos2025} retain explicit matter on a heavy-hexagonal
lattice and also omit the plaquette term. Stelea
\emph{et al.}~\cite{Stelea2026} retain both the matter register and
ancillas on a $5\times4$ lattice with plaquette interactions, and use the
resulting Gauss-law and ancilla checks for local postselection, together
with noise rescaling based on Clifford perturbation theory. In the present
work every qubit is a gauge link. At the same qubit count we represent
63 links and 40 vertices compared with 31 and 20 in Ref.~\cite{Stelea2026}, and
both the star and the plaquette interactions are evolved. The price is the
absence of any local check operator, which motivates the mitigation strategy
of Sec.~\ref{sec:odr}.

\begin{table*}[t]
\caption{Registers and methods of digital simulations of $(2+1)$-dimensional
$\mathbb Z_2$ gauge theories with matter on superconducting processors
that are closest to the present work. Gauge links, matter or sector qubits
and ancillas are counted separately.}\label{tab:related_experiments}
\centering\footnotesize
\begin{tabular}{lcccc}
\toprule
 & Cochran \emph{et al.}~\cite{Cochran2025} & Gyawali \emph{et al.}~\cite{Gyawali2026} & Stelea \emph{et al.}~\cite{Stelea2026} & This work\\
\midrule
Matter vertices & 12 & 32 & 20 & 40\\
Gauge links & 17 & 49 & 31 & 63\\
Matter or sector qubits & 0 & 32 & 20 & 0\\
Ancilla qubits & 18 & 0 & 12 & 0\\
Total qubits & 35 & 81 & 63 & 63\\
Magnetic plaquette term & yes & no & yes & yes\\
Product formula & first order & second order & second order & second order\\
Noise treatment & postselection, rescaling & postselection, rescaling & Gauss-law and ancilla checks & orbit-wise ODR\\
\bottomrule
\end{tabular}
\end{table*}

In the conventions of Ref.~\cite{Cochran2025} the star and plaquette
operators are $A_v^{\rm C}=\prod_{\ell\ni v}Z_\ell^{\rm C}$ and
$B_p^{\rm C}=\prod_{\ell\in\partial p}X_\ell^{\rm C}$. That experiment evolves
17 link qubits with a first-order product formula, in which 18 ancillas
mediate the multi-link interactions, with eight layers and 116 two-qubit
gates per cycle. Reference~\cite{Gyawali2026} simulates, in a fixed sector
$s_v=\pm1$, the Hamiltonian
\begin{equation}\label{eq:gyawali}
\begin{aligned}
 H_{\rm G}^{(\bm s)}={}&\sum_{\ell}(J_{\rm G}Z_\ell+h_{\rm G}X_\ell)\\
 &+\mu\sum_v s_v\prod_{\ell\ni v}X_\ell ,
\end{aligned}
\end{equation}
which is Eq.~\eqref{eq:singlet} at $K=0$, up to the signs of the couplings
and the choice of axes. Their two-dimensional experiment uses 49 gauge and
32 matter qubits and a second-order cycle with six layers of two-qubit
gates, with local postselection on the gauge constraints and a rescaling by
reference circuits. Reference~\cite{Stelea2026} uses the couplings
$(h_z,h_x,J_v,J_p)$, which correspond to $(g,J,h,K)$ here
[Eq.~\eqref{eq:dictionary}], and a second-order product formula with up to
15 steps of $\dt=0.3$. The second-order product formula, the reduction to a
fixed sector and the rescaling of observables by reference circuits are thus
established elements, and none of them is claimed as new here.

The correspondence~\eqref{eq:prior_dictionary} concerns the Hamiltonian
only. Comparing the accuracy of two hardware encodings requires the same
lattice, initial state, ideal time evolution and observables. Our 63-link
experiment and the 31-link experiment of Ref.~\cite{Stelea2026} use different
lattices and product formulas. A direct comparison of the ideal dynamics
is possible for the smaller benchmark in Fig.~A3 of that reference, as
shown in Appendix~\ref{app:exact31}.

\section{Noise mitigation and analysis details}\label{app:odr}\label{app:odrdetails}
This appendix documents the mitigation protocol that is summarized in
Sec.~\ref{sec:odr}, the statistics of its acceptance tests, the classical
reference, and two diagnostics that are not used for the conclusions of the
main text.

\subsection{Echo calibration of the response}\label{app:odr-echo}
Operator decoherence renormalization corrects an expectation value for the
attenuation that the same operator suffers in a reference circuit with a
known outcome~\cite{Farrell2024PRXQ,Farrell2024PRD}. It belongs to a family
of methods that estimate the effect of noise from circuits of the same
structure as the circuit of
interest~\cite{Urbanek2021,Rahman2022,Cai2023}, as an alternative to the
extrapolation to the zero-noise limit~\cite{Temme2017,Kim2023}. Such a rescaling is best
justified for stochastic Pauli noise, a form into which general noise can be
tailored by randomized compiling~\cite{Wallman2016}. Related approaches use
the structure of Pauli noise to mitigate entire measured
distributions~\cite{Gonzales2025}, or combine error detection with
probabilistic error cancellation~\cite{Yuan2026}. We do not propose a new
method. The form used here differs from a single rescaling factor in three
respects: the response is affine, it is fitted to several reference
preparations, and it is pooled over the symmetry of the problem. It is
applied with acceptance rules that were fixed in advance.

The reference circuits are echo circuits. A forward evolution with the
circuit of Sec.~\ref{sec:strang} is followed by its inverse, so that the
ideal final state is the initial product state. They are compiled to the
same depth as the physics circuits, on the same qubits and with the same
number of two-qubit gates, and are executed interleaved with the physics
circuits within every acquisition block. For a local Pauli observable $O$ and a set
of reference preparations $r$, in which the ideal expectation value
$x_{O,r}$ of $O$ is known, the measured value $y_{O,r}$ is modeled as
\begin{equation}\label{eq:affine}
 y_{O,r}=a_Ox_{O,r}+b_O+\epsilon_{O,r},\qquad
 \widehat{\avg O}_{\rm corr}=\frac{\widehat{\avg O}_{\rm raw}-\hat b_O}{\hat a_O},
\end{equation}
with a gain $a_O$ and an offset $b_O$ for every observable and every depth.
The second relation is the correction that is applied to the physics
circuit of the same depth. The offset allows for a response that is not
symmetric under $O\to-O$, which a pure rescaling cannot describe.

The lattice, the initial state and the circuit are invariant under the
rotation $\mathcal R$ of Eq.~\eqref{eq:c2}, so that $O$ and
$\mathcal RO\mathcal R^\dagger$ have the same ideal expectation value in the
physics circuit. We pool the data of the two partners and fit one gain and
one offset per orbit. This reduces the statistical uncertainty, but it is
adequate only if the two partners respond alike. If they do not, the pooled
fit predicts neither of them well and fails the test described below.

Echo circuits exist for even numbers of steps, up to 10 for $g=0$ and $0.5$
and up to 18 for $g=2$ and $4$. For a physics circuit with an odd number of
steps, which includes the last, shorter step of each schedule, the gain and
the offset are the arithmetic means of those at the two neighboring even
depths. This rule was fixed before the analysis. No classical result enters
the calibration at any point.

\subsection{Acceptance criteria}\label{app:odr-accept}
A calibration is accepted if
\begin{align}\label{eq:odrchecks}
 & \hat a_O>0.05,\qquad \hat a_O>5\,\mathrm{SE}(\hat a_O),\nonumber\\
 & \mathrm{RMSE}_{\rm LOPO}\le0.06,
\end{align}
where $\mathrm{SE}$ is the standard error of the fitted gain and
$\mathrm{RMSE}_{\rm LOPO}$ is the root-mean-square error with which the fit
predicts each reference preparation when that preparation is left out of the
fit. The first two conditions require a signal that is large enough to be
inverted, and the third that the affine model describes the response. At
interpolated depths both neighboring calibrations must pass. A channel is
also rejected if the inversion fails in more than $5\%$ of the samples of
either bootstrap ensemble of Sec.~\ref{app:odr-unc}. Because a circuit with
an odd number of steps needs both of its neighbors, one failed calibration
removes up to three consecutive time points of an observable. A failed
calibration at depth zero, for instance, removes the point at $T=0$ and the
point after the first step, as in Fig.~\ref{fig:intmatter}.

These rules were set before the data were compared with the classical
reference and were not adjusted afterwards. A rejected channel is not
reported. It is neither extrapolated nor replaced, and the average over a
region is reported only if every observable of that region is accepted at
that time. Otherwise the average is missing, and it is not replaced by the
average over the accepted part of the region.

The inversion in Eq.~\eqref{eq:affine} does not preserve the physical
range. A corrected Pauli expectation value can lie outside $[-1,1]$, and a
derived occupation can be negative. Such values are not clipped. Acceptance
of a calibration, physical plausibility of the corrected value and
agreement with the classical reference are three separate statements.

\subsection{Uncertainties}\label{app:odr-unc}
Two bootstrap ensembles of 400 samples each are used. The first resamples
the shots with a Gaussian model that retains the full covariance between
observables measured in the same shots. The second resamples the eight
complete acquisition blocks and includes a Student-$t$ inflation for the
small number of blocks. The statistical envelope, shown as error bars in the
figures, is the union of the two $95\%$ intervals. It is conditional on the
calibration model, namely on the transfer of the response from the echo to
the physics circuit, on the affine form, on the pooling of the symmetry
partners and on the interpolation at odd depths, and it is not a
simultaneous confidence band. Correlations that arise from shared reference
circuits and shared shots are retained when regional averages are formed.

The diagnostic envelope, shown as a shaded band, widens the statistical
envelope in quadrature by an indicator $s$ of the sensitivity of the result
to the analysis. For a mitigated value $\hat O$ with the statistical
envelope $[\hat O-\delta_-,\hat O+\delta_+]$, it is the interval
\begin{equation}\label{eq:diagenv}
 \Big[\hat O-\sqrt{\delta_-^2+s^2},\ \hat O+\sqrt{\delta_+^2+s^2}\,\Big],
\end{equation}
with
\begin{equation}\label{eq:sysind}
\begin{aligned}
 s^2={}&\max\!\big(0,\Delta_{\rm lc}^2-\sigma_{\rm lc}^2\big)
 +\max\!\big(0,\Delta_{\mathcal R}^2-\sigma_{\mathcal R}^2\big)\\
 &+s_{\rm ref}^2+s_{\rm lag}^2 .
\end{aligned}
\end{equation}
None of the four terms uses the classical reference: (i) $\Delta_{\rm lc}$
is the change of the estimate when the
echo is matched to the physics circuit by the light cone of the observable
instead of by the depth of the circuit, (ii) $\Delta_{\mathcal R}$ is half
the difference between the
two symmetry partners when they are calibrated separately instead of
jointly, (iii) $s_{\rm ref}$ is the scatter of the echo response across the
reference
preparations in excess of shot noise, multiplied by the magnitude of the
estimate, and (iv) $s_{\rm lag}$ is the change of the estimate if the
dynamics on the device
ran slow by the fraction $\kappa(1-a/a_0)$, where $a$ and $a_0$ are the
gains at the given depth and at depth zero and $\kappa=0.5$. Here
$\sigma_{\rm lc}$ and $\sigma_{\mathcal R}$ are the statistical errors of
$\Delta_{\rm lc}$ and $\Delta_{\mathcal R}$, so that terms (i) and
(ii) enter only to the extent that they exceed their own statistical error.
A term that is not available is omitted, which is the case for term (i) in
the interior average of Fig.~\ref{fig:intmatter}. For a regional average,
$\delta_\pm$ and $s$ are evaluated for the average itself.
The diagnostic envelope indicates the sensitivity of a result to these
choices. Neither envelope is a bound on the systematic error.

\subsection{Statistics of the calibration}\label{app:odr-stat}
In total 3,072 calibrations were fitted, and 1,056 of them were rejected.
A calibration refers to one orbit at one echo depth and one coupling. There
are 96 orbits, the 52 orbits of the $X$-basis observables of the main text
and 44 orbits of $Z$-basis observables (32 of links and 12 of plaquettes).
The echo depths are $0,2,\dots,10$ for $g=0$ and $0.5$ and $0,2,\dots,18$
for $g=2$ and $4$.
The failure categories overlap: 174 calibrations have a gain of at most
$0.05$, 89 fail the test of five standard errors, and 884 fail the
prediction test. The weak gain is therefore not the main cause of
rejection. Most rejected calibrations have a sufficient signal that the
pooled affine model does not describe. An example is the star orbit with
the support $(10,11,17,18)$ at depth zero, whose two members have the
separate gains $0.807$ and $0.964$. The pooled fit has a prediction error of
$0.079$ and is rejected.

The gains decrease with the depth of the circuit. At the final time the
median gain of the accepted star channels is $0.25$ for $g=0$ and $0.5$ and
$0.13$ to $0.14$ for $g=2$ and $4$, and that of the accepted link channels is
$0.33$ to $0.34$ and $0.19$ to $0.21$, respectively. The correction thus
amplifies the measured star signal by a factor of four to eight.

\begin{figure*}[t]
\centering
\includegraphics[width=\textwidth]{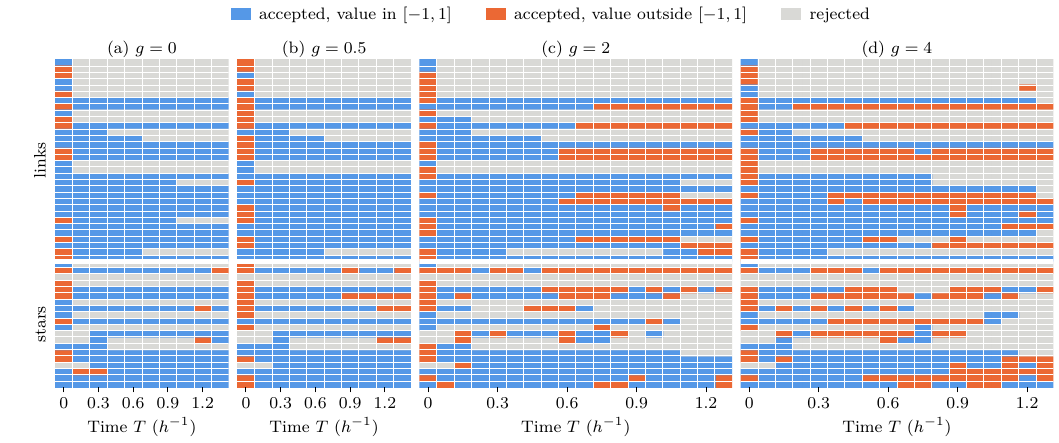}
\caption{Outcome of the acceptance tests for the 52 local observables at
every time point and coupling. The rows are the 32 link orbits, ordered by
the qubit index of their representative, and the 20 star orbits, ordered by
the coordinates of their vertex. The columns are the circuit steps. Blue:
accepted, corrected value inside $[-1,1]$. Orange: accepted, corrected value
outside $[-1,1]$. Gray: rejected. Acceptance tests the calibration and does
not certify the absence of bias.}\label{fig:acceptmap}
\end{figure*}

Of the 2,912 channels of the physics circuits, 1,129 are rejected and
1,783 accepted (Table~\ref{tab:accept}). Figure~\ref{fig:acceptmap} shows
the outcome for every observable and time point. For $g=0$ and $g=0.5$ the
rejections are concentrated on a subset of the observables, which is
rejected at all times except $T=0$. For $g=2$ and $g=4$ further
channels are lost as the circuits become deeper. Among the accepted
channels, 408 corrected Pauli values lie outside $[-1,1]$, and for 94 of
them the entire statistical envelope does. They occur where the ideal
expectation value is close to $\pm1$: 106 of them at $T=0$, and 381 at
points where the reference exceeds $0.9$ in magnitude.

\begin{figure}[tbp]
\centering
\includegraphics[width=\columnwidth]{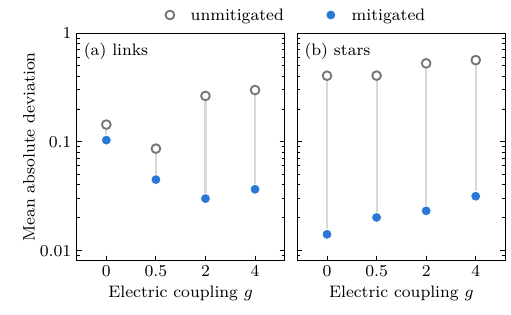}
\caption{Mean absolute deviation of the Pauli expectation values from
PP80k without mitigation (open circles) and with mitigation (filled
circles), for (a) the single-link operators and (b) the pooled star
operators of weights one, two and four, on a logarithmic scale. Only accepted channels for which PP20k and PP80k agree
are included, and the same channels enter both values.}\label{fig:odrmae}
\end{figure}

Figure~\ref{fig:odrmae} compares the unmitigated and the mitigated
expectation values with PP80k, on the accepted channels for which PP20k and
PP80k agree. The same channels enter both values. The numbers of channels are
207, 208, 263 and 269 for the links and 127, 127, 198 and 203 for the stars,
for $g=0$, $0.5$, $2$ and $4$. The deviations within a panel are correlated,
because the channels share reference circuits and acquisition blocks, and
they are descriptive measures and not independent tests.

\subsection{Classical reference}\label{app:odr-classical}
The classical reference propagates each observable through the circuit of
the experiment in the Heisenberg picture and truncates the operator to a
fixed number of Pauli terms~\cite{Rudolph2025,Begusic2024}. Two budgets are
used, 20,000 and 80,000 terms. The two results are taken to agree when their
Pauli expectation values differ by less than $0.02$. Of the 2,912
comparisons with the experiment, 336 fail this test. They are retained, and
a regional average is flagged in the figures when the test fails for at
least one of its constituents. A reference that passes the test is stable
against the truncation at this level, which is not a certificate of
exactness.

For the tensor-network checks in Figs.~\ref{fig:stringflux}(c) and
\ref{fig:fixedpair}(c), we evolved the initial string on all 63 links
with the same second-order circuit at $h=K=1$, $J=0.25$, $g=2$ and
$\Delta t=0.075$. Each MPS site contains the seven link qubits in one
medial row. Increasing the bond dimension from $\chi=48$ to $64$ changed
the seven-link mean flux at step 14 by $3.6\times10^{-5}$ and the mean
matter occupation of the two interior vertices at step 16 by
$2.8\times10^{-6}$.

For the independent PEPS evolution we grouped each row into blocks of
three and four qubits. At bond dimension $D=32$ we obtained the flux by
contracting the seven rows containing the string, with belief-propagation
messages from the two outer rows~\cite{Tindall2024}. At $D=28$ the same prescription gave
$0.8299$, compared with $0.8286$ from contracting all nine rows of the
same PEPS. These comparisons test numerical stability. The absolute error
of the flux reference remains undetermined.

\subsection{Further diagnostics}\label{app:odr-diag}
\begin{figure*}[t]
\centering
\includegraphics[width=\textwidth]{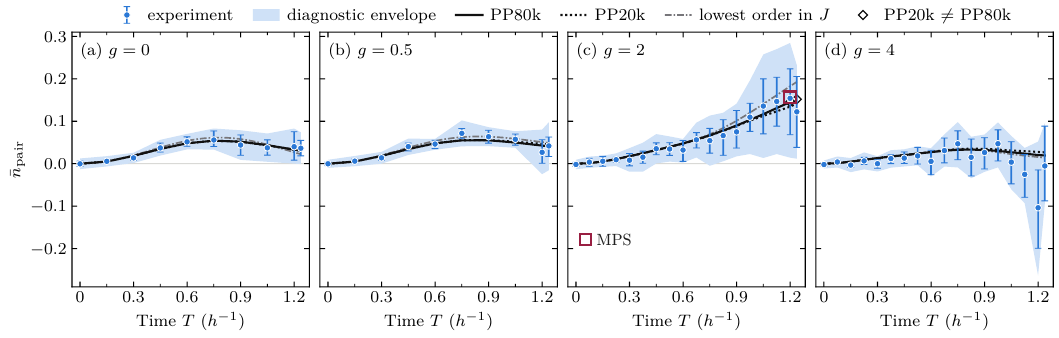}
\caption{Mean dynamical matter occupation $\bar n_{\rm pair}$ of the two
interior vertices $(4,-2)$ and $(4,1)$, the only interior orbit that is
accepted at all times and couplings. The open square in panel (c) is the row MPS at
$T=1.20$. Symbols, error bars, band and lines as
in Fig.~\ref{fig:intmatter}.}\label{fig:fixedpair}
\end{figure*}

\emph{Fixed pair of interior vertices.} The two interior vertices $(4,-2)$
and $(4,1)$ are related by the rotation $\mathcal R$ and form the only
interior orbit that is accepted at every time point and coupling. Their
occupation is shown in Fig.~\ref{fig:fixedpair}. At $g=2$ and the penultimate time $T=1.20$, the measured mean is $\bar n_{\rm pair}=0.1541$ with statistical envelope $[0.0683,0.2232]$.
The row MPS at $\chi=64$ gives $0.15635$, a difference of $0.0023$ from
the measured central value. At $g=2$ and $T=1.2375$ it
is $0.122$ with the statistical interval $[0.038,0.205]$, compared with
$0.142$ from PP20k and $0.152$ from PP80k, whose stability flag fails at
this time. Since this pair was selected by its acceptance, we do not use it
in place of the average over the six interior vertices, which is missing at
the last three time points for $g=2$.

\begin{figure}[tbp]
\centering
\includegraphics[width=\columnwidth]{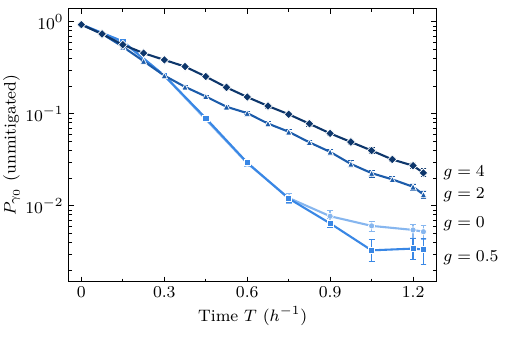}
\caption{Fraction of shots in which all seven links of the initial path are
occupied, Eq.~\eqref{eq:projector}, without mitigation, on a logarithmic
scale. The error bars are the statistical envelopes.}\label{fig:rawpath}
\end{figure}

\emph{Probability of the fully occupied path.} Figure~\ref{fig:rawpath}
shows the fraction of shots in which all seven links of the initial path are
occupied, Eq.~\eqref{eq:projector}, without any mitigation. It is $0.94$
at $T=0$, where the ideal value is one, and decreases to $0.005$, $0.003$,
$0.013$ and $0.023$ at the final time for $g=0$, $0.5$, $2$ and $4$. No mitigation of this
seven-qubit projector was validated, and no classical reference for it was
computed. Its decrease does not distinguish the motion of the string from
its breaking, nor either of them from the accumulation of errors.

\subsection{Data record}\label{app:audit}
The data were retrieved from 160 jobs on \texttt{ibm\_phoenix}. They contain
4,992 circuit executions, 624 in each of eight complete acquisition blocks,
and 4,440,064 shots, with 698~s of processor time as reported by the
provider. Every record is matched to a planned circuit through the hash of
the compiled circuit, the 624 hashes agree with those recorded before
submission, and every measured bit string has 63 bits. No job was
resubmitted, and the analysis used the original program with the criteria
of Sec.~\ref{app:odr-accept}, without retuning against the classical
reference. The submitted program is identified by the
SHA-256 digest
\begin{quote}
\ttfamily\scriptsize
\noindent de6a3e194195c6030f6bc66837f7f2bbad93\\
\noindent bd3af2220bf3d2323124fe548a46
\end{quote}

\section{Benchmarks on 12 and 31 links}\label{app:exact31}

\subsection{Reproduction of Fig.~A3 of Stelea \textit{et al.}}\label{app:benchmarkAthree}
A direct check of the link-only encoding is provided by the $3\times3$
lattice of matter vertices in Appendix~C.4 of Ref.~\cite{Stelea2026}. It
has 12 gauge links and four plaquettes. Four initially occupied links form
an L-shaped string between opposite corners. All $\eta_v=+1$, so its ends
carry dynamical matter. We take $J/h=0.25$, $K/h=1$ and
$g/h=0,0.25,0.5,1,2,4$, using the coupling dictionary of
Eq.~\eqref{eq:dictionary}.

We evolved the initial state under the time-independent link Hamiltonian
in the $2^{12}$-dimensional sector. On each of the five vertices of the
path the matter occupation was reconstructed from its star, and on each
of the four links we evaluated the flux occupation. We compared all nine
observables with the black continuous-time curves in Fig.~A3 of
Ref.~\cite{Stelea2026}. Across the six couplings and the 15 plotted times
$ht=0,0.3,\ldots,4.2$, the largest absolute difference in the 810
occupations was $9.4\times10^{-7}$, at the precision of the coordinates
in the published vector figure.

\begin{figure*}[tbp]
\centering
\includegraphics[width=.92\textwidth]{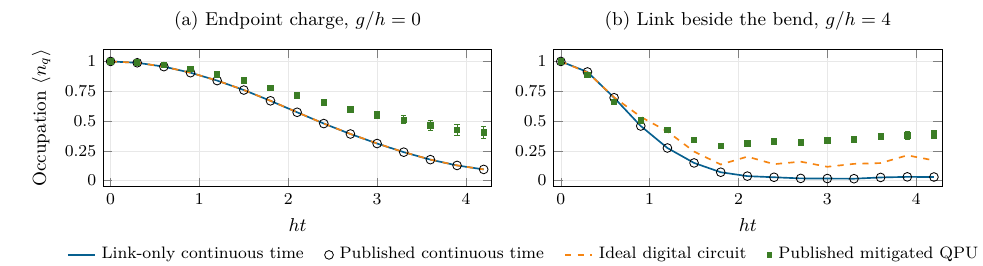}
\caption{Occupations on an L-shaped string on $3\times3$ vertices. The
solid lines give continuous-time evolution in the link-only encoding, and
the open circles are the continuous-time values extracted from Fig.~A3 of
Ref.~\cite{Stelea2026}. The dashed lines give the corresponding noiseless
second-order circuit with $h\dt=0.3$. The filled squares and error bars
are the mitigated QPU measurements reported in that figure.}
\label{fig:steleaAthree}
\end{figure*}

The step size used in Ref.~\cite{Stelea2026} also matters for interpreting
its QPU data. We applied its symmetric product formula,
Eq.~\eqref{eq:paperstrang}, with $h\dt=0.3$ to the same initial state.
At $g/h=4$ and $ht=3.9$ the link just before the bend (fourth column
of Fig.~A3) has occupation $0.0305$ in continuous time and $0.2113$ in
the noiseless digital evolution. The published mitigated QPU value is
approximately $0.379$. At this point the finite step accounts for about
half the difference between the measurement and continuous time.
Figure~\ref{fig:steleaAthree} shows this link and one endpoint at $g=0$.

\begin{figure}[tbp]
\centering
\includegraphics[width=\columnwidth]{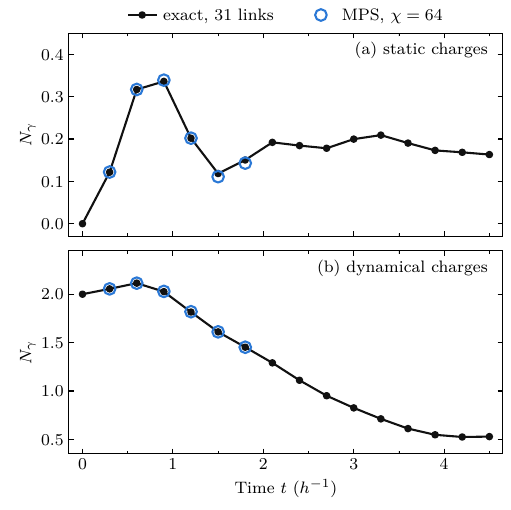}
\caption{Dynamical matter $N_\gamma$ on the six vertices of the string on
the lattice of $5\times4$ vertices at $g=0$, for (a) static and (b)
dynamical charges at the ends of the string. The dots joined by a
line give the exact evolution of the digital circuit with $\dt=0.3$
on 31 link qubits. Circles give the MPS results with bond dimension
$\chi=64$.}\label{fig:exact31compare}
\end{figure}

\subsection{The 31-link lattice and its circuit}
The lattice has $5\times4$ vertices, 31 links, of which 16 are horizontal and
15 vertical, and 12 plaquettes. The experiment of Ref.~\cite{Stelea2026}
encodes it in 63 qubits, 31 for the gauge field, 20 for the matter and 12
ancillas. In the link-only formulation it occupies 31 qubits, which we label
as
\begin{align}\label{eq:31label}
q(H_{x,y})&=4y+x,\\
q(V_{x,y})&=16+5y+x,\nonumber
\end{align}
for the horizontal link from $(x,y)$ to $(x+1,y)$, with $0\le x\le3$ and
$0\le y\le3$, and for the vertical link from $(x,y)$ to $(x,y+1)$, with
$0\le x\le4$ and $0\le y\le2$. The couplings and operators of
Ref.~\cite{Stelea2026} correspond to ours as
\begin{align}\label{eq:dictionary}
(h_z,h_x,J_v,J_p)&=(g,J,h,K),\\
\sigma^z\leftrightarrow\Xt,\quad
&\tau^x\sigma^x\tau^x\leftrightarrow\Zt,\quad
\tau^z\leftrightarrow\eta_vA_v.\nonumber
\end{align}

We consider the string of five links that joins the vertices $(0,1)$ and
$(4,2)$ through the vertical link at $x=2$,
$\gamma=\{4,5,23,10,11\}$, which is invariant under the rotation by
$180^\circ$ about the center of the lattice, and two sectors. In the sector
with static charges, $\eta_v=-1$ at the two ends of the string, and the
initial state contains no dynamical matter. In the sector with dynamical
charges, $\eta_v=+1$ everywhere, and the initial state contains a dynamical
charge at each end of the string. The couplings are $J=0.25$, $h=K=1$ and
$g=0$. We use the product formula of Ref.~\cite{Stelea2026}, which groups
the terms by their Pauli axis,
\begin{align}\label{eq:paperstrang}
 H_A&=-g\sum_\ell\Xt_\ell-h\sum_v\eta_vA_v,\nonumber\\
 H_B&=-J\sum_\ell\Zt_\ell-K\sum_pB_p,\nonumber\\
 U(\dt)&=e^{-iH_A\dt/2}e^{-iH_B\dt}e^{-iH_A\dt/2},
\end{align}
with 15 steps of $\dt=0.3$. This splitting differs from that of
Eq.~\eqref{eq:split}. Both are second-order formulas for the same
Hamiltonian, with different errors at a finite step. Figure~\ref{fig:exact31compare}
and Table~\ref{tab:exact31full} benchmark the ideal circuit for the path
specified here. We use Fig.~A3 of Ref.~\cite{Stelea2026} for the pointwise
comparison with published data.

\begin{table}[tbp]
\caption{Dynamical matter $N_\gamma$ on the string of the lattice of
$5\times4$ vertices at $g=0$. We give the exact values for the circuit with
$\dt=0.3$ and the MPS values with $\chi=64$ where available.}\label{tab:exact31full}
\begin{ruledtabular}
\begin{tabular}{ccccc}
 & \multicolumn{2}{c}{Static charges} & \multicolumn{2}{c}{Dynamical charges}\\
$t$ & exact & MPS & exact & MPS\\\hline
0.0 & 0.000000 & -- & 2.000000 & --\\
0.3 & 0.121640 & 0.122 & 2.055020 & 2.055\\
0.6 & 0.316903 & 0.317 & 2.114076 & 2.114\\
0.9 & 0.336020 & 0.339 & 2.026273 & 2.029\\
1.2 & 0.201920 & 0.202 & 1.815290 & 1.819\\
1.5 & 0.118399 & 0.111 & 1.610446 & 1.611\\
1.8 & 0.150446 & 0.143 & 1.452526 & 1.452\\
2.1 & 0.192144 & -- & 1.290727 & --\\
2.4 & 0.184480 & -- & 1.110591 & --\\
2.7 & 0.178142 & -- & 0.951146 & --\\
3.0 & 0.199734 & -- & 0.825417 & --\\
3.3 & 0.209207 & -- & 0.712191 & --\\
3.6 & 0.190384 & -- & 0.611562 & --\\
3.9 & 0.173094 & -- & 0.547286 & --\\
4.2 & 0.168559 & -- & 0.524675 & --\\
4.5 & 0.163272 & -- & 0.528692 & --\\
\end{tabular}
\end{ruledtabular}
\end{table}

\subsection{Exact evolution at vanishing electric coupling}
At $g=0$ every plaquette operator commutes with the Hamiltonian and with
every star operator,
\begin{equation}
[B_p,H_{\rm sing}]_{g=0}=0,\qquad[B_p,A_v]=0.
\end{equation}
The 12 plaquette eigenvalues $\bm b\in\{\pm1\}^{12}$ divide the Hilbert
space of dimension $2^{31}$ into 4,096 sectors of dimension $2^{19}$, and
the initial state, a product state in the electric basis, has the weight
$2^{-12}$ in each of them. For an observable $O$ that commutes with all
$B_p$, such as any function of the star operators,
\begin{equation}\label{eq:sectorexact}
\avg{O(t)}=2^{-12}\sum_{\bm b\in\{\pm1\}^{12}}\avg{O(t)}_{\bm b},
\end{equation}
where every term is obtained by evolving a state of $2^{19}$ amplitudes with
the product formula~\eqref{eq:paperstrang}. The plaquette term contributes
only a phase within a sector. The rotation by $180^\circ$ relates the
sectors in pairs, which leaves 2,080 inequivalent sectors with the weights
one or two. Equation~\eqref{eq:sectorexact} is exact for the digital
circuit, up to floating-point errors, and was checked against simulations of
the full state vector on lattices of $3\times2$ and $3\times3$ vertices,
with a largest deviation of $1.5\times10^{-14}$. Here we use the
sector decomposition for the digital evolution of the matter
occupations. The link occupations and path projectors do not commute
with the plaquette operators and require coherences between sectors.

\subsection{Results}
We evaluate the dynamical matter on the six vertices of the string,
$N_\gamma=\sum_{v\in\gamma}\avg{n_v}$ (Fig.~\ref{fig:exact31compare} and
Table~\ref{tab:exact31full}). In the sector with static charges $N_\gamma$
rises to $0.34$ at $t=0.9$, falls to $0.12$ at $t=1.5$ and remains between
$0.16$ and $0.21$ for $t\ge2.1$. This early decrease in the noiseless
circuit differs from the monotonic growth reported for the static-charge
measurement in Fig.~2(B) of Ref.~\cite{Stelea2026}. In the sector with dynamical charges it
starts from two, the charges at the two ends, rises slightly to $2.11$ at
$t=0.6$, and then decreases to $0.53$ at $t=4.2$. This quantity counts the
matter remaining on the specified six vertices.

An earlier matrix-product-state~\cite{OstlundRommer1995,Schollwock2011,Orus2019} simulation of the
same circuit with the bond
dimension $\chi=64$ is available at the six times $t=0.3,\dots,1.8$. For $N_\gamma$ its
mean absolute deviation from the exact values is $0.0031$ in the sector with
static charges and $0.0013$ in the sector with dynamical charges, with
largest deviations of $0.0074$ and $0.0037$. For this observable and these
times the $\chi=64$ simulation reproduces the exact $N_\gamma$ on the
31-link lattice to within $0.008$.

\section{Joint measurements on 35 links}\label{app:joint35}
\subsection{Choice of the patch}

We first tested the measurement of Eq.~\eqref{eq:joint35} on the
central link of the 63-qubit patch. This was a separate run at
$g=2h$ and $K=h$ with seven steps of $h\dt=0.15$ and 294\,912
shots. Fitting the $J=0$ references gave gains of $0.0284$ and
$0.0374$ for the two stars, both below $0.05$. We therefore looked
for a smaller rectangle that allowed us to move the center to a
different group of qubits and still retain both complete stars.
The gains in this test refer to the new preparations and circuit
depth. The time series in Sec.~\ref{sec:results} uses a separate
echo calibration.

We used the rectangle of IBM Phoenix with corners 70, 76, 116 and
110. The initial path runs through physical qubits 75, 84, 93, 102
and 111. At its central link the two stars act on
$\{92,93,102,103\}$ and $\{83,84,93,94\}$. Their product cancels
the shared qubit, so that $A_vA_w$ and $A_vA_w\Xt_\ell$ have weights
six and seven. These terms distinguish the simultaneous occupation
of both vertices from their separate mean occupations.

\subsection{Local joint probabilities}

For each coupling and time, we interleaved the uniform circuit with
four reference preparations and four independent controls. We used
eight blocks, each with 64 randomizations of 256 shots per circuit,
and twirled both the gates and the
measurements~\cite{Wallman2016,vandenBerg2022}. The two depths have
328 and 656 controlled-$Z$ gates, respectively. At a given depth all
settings share a common sequence of native gates and differ only in
the angles of the $Z$ rotations.

There are nine settings at each of six combinations of coupling
and time, giving 131\,072 shots per setting and 7\,077\,888 shots
in total.

With $J=0$ the stars are conserved. The electric field of a single
link can still change under a plaquette flip. We used the straight string, two
states with a charge on one or the other of the two vertices, and a
deformed string to fit a gain and an offset separately for each of
the seven products in Eq.~\eqref{eq:joint35}, as in
Eq.~\eqref{eq:affine}. In terms of the physical qubit indices the
sets flipped relative to the straight string are $\varnothing$,
$\{92,113\}$, $\{94,73\}$ and $\{82,83,92,93,104,105,114,115\}$,
respectively. These four preparations include both signs of
each expectation value. For a separate control we flipped $\{82,93,104\}$ to put charges
on both central vertices and evolved at $J=0$. The other three
controls started from the straight string. We allowed
hopping of strength $0.50h$ on the central link alone, or hopping of
strength $0.60h$ on the six other links incident on $v$ or $w$, with
and without the central hopping of the same strength. All plaquettes
remain active. For these circuits the states generated by the twelve
plaquette flips and at most seven independent link flips span a space
of dimension at most $2^{19}$. We evolved the digital circuit exactly
within that space, including the evolution of the reference states.
None of the controls entered the fit.

An initial test of the difference $P_{\rm gap}-D$ on the rectangle
centered on qubit 93 failed its prescribed tolerance. We used that sample to
design the direct measurement and excluded it from subsequent fits.
Before acquiring fresh data we required a positive lower endpoint for
each gain, a central value of at least $0.05$ and five bootstrap
standard deviations, and a positive gain in each half of the data.
We required the entire statistical interval for $P_{\rm gap}$ to
lie within $0.05$ of the planted-pair reference and within $0.02$
of each of the three hopping references. The difference between
the seven-link and six-link controls had to be positive and within
$0.03$ of its exact value throughout the interval.

We resampled the eight paired blocks, the randomizations within each
circuit and the joint outcomes within each block in three separate
sets of 4000 draws. Each draw includes a new calibration fit. We
quote the outer endpoints of the three pointwise 95\% percentile
intervals. An independent test of the controls preceded the six uniform
measurements. All six settings passed their respective tests.
For a check of the sensitivity to calibration error, in each draw
we subtracted from a difference the sum of the largest absolute
errors on the four controls at the two settings. At $hT=1.05$ the
lower endpoints of the excess at $g=2h$ over $g=0$ and $4h$ remain
$0.154$ and $0.133$, respectively. This check is empirical, since
the response of the uniform circuit can differ from those of the
controls.

\begin{table}[t]
\caption{Joint probability on the 35-link lattice. The interval refers
to the mitigated estimate. The MPS calculation uses the same step
size and bond dimension 128.}\label{tab:joint35}
\centering\small
\setlength{\tabcolsep}{3.4pt}
\begin{tabular}{@{}ccrrrr@{}}
\toprule
$hT$ & $g/h$ & Raw & Mitigated & 95\% interval & MPS\\
\midrule
0.525 & 0 & 0.0455 & 0.0279 & $[0.0260,0.0298]$ & 0.0290\\
      & 2 & 0.0716 & 0.0627 & $[0.0596,0.0658]$ & 0.0631\\
      & 4 & 0.0639 & 0.0536 & $[0.0508,0.0567]$ & 0.0535\\
\midrule
1.050 & 0 & 0.0535 & 0.0107 & $[0.0081,0.0135]$ & 0.0202\\
      & 2 & 0.1514 & 0.1927 & $[0.1874,0.1977]$ & 0.1924\\
      & 4 & 0.0624 & 0.0341 & $[0.0308,0.0376]$ & 0.0339\\
\bottomrule
\end{tabular}
\end{table}

At $hT=1.05$ the $g=0$ prediction exceeds the upper statistical
endpoint by $0.0067$. At this setting the controls with hopping on the six
neighboring links and on all seven links gave $-0.0049$ and $0.0048$, against
the exact values $0.0024$ and $0.0177$. The calibration thus reads low by a
similar amount on these controls, within their tolerance of $0.02$. At $g=2h$
the connected correlation agrees
well ($0.1116$ on the processor and $0.1118$ in the MPS).
The MPS values of $\avg{n_v n_w}$ and $\avg{e_\ell}$, $0.2694$
and $0.2990$, both lie outside the statistical intervals of the
measured values, $0.2583$ and $0.3140$.

On a second rectangle centered on qubit 46 the planted-pair interval
$[0.9109,0.9445]$ extended below the allowed floor of $0.9173$.
We therefore stopped before the uniform measurement there.

\subsection{Bounds on the probability of an empty cut}\label{app:cutbounds}
\begin{figure}[tbp]
\centering
\includegraphics[width=\columnwidth]{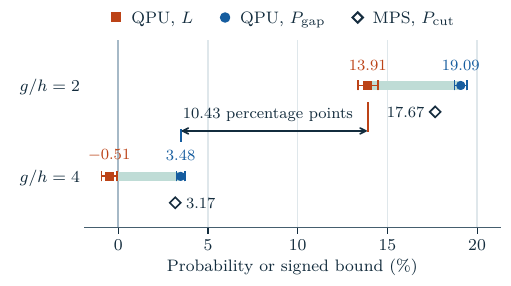}
\caption{Bounds on the probability $P_{\rm cut}$ of finding $v$ and $w$
charged with all five crossing links empty, after evolving the string of
Fig.~\ref{fig:cut35}(a) for four steps on 35 qubits, at $hT=1.05$. The
circles give the probability $P_{\rm gap}$ of a charged gap on the central
link. Subtracting the contributions of the four other crossing links gives
the lower bound $L$ of Eq.~\eqref{eq:cutbounds35} (squares). The shaded
segments extend from $\max(0,L)$ to $P_{\rm gap}$. Whiskers denote pointwise
$95\%$ statistical intervals. The arrow compares the lower bound at $2h$
with the upper bound at $4h$. Open diamonds give $P_{\rm cut}$ computed
directly with a matrix product state for the same circuit.}
\label{fig:cutbounds35}
\end{figure}

Figure~\ref{fig:cutbounds35} shows the bounds of
Eq.~\eqref{eq:cutbounds35} that are listed in Table~\ref{tab:bounds35}. They
were obtained in the independent four-step measurement that is described in
Appendix~\ref{app:cut35}.

Relative to the probability of a charged gap the lower estimate at $g=2h$ is
the fraction $L/P_{\rm gap}=0.728$, with the statistical interval
$[0.705,0.752]$. Without the reference subtraction of
Eq.~\eqref{eq:cutref35} the lower estimate is $0.1009$ and the fraction
$0.529$. With the allowance for the largest deviations on the control
circuits (Appendix~\ref{app:cut35}) the corresponding statistic is $0.475$,
with the interval $[0.427,0.520]$. In the MPS simulation
$L/P_{\rm gap}=0.711$ and $P_{\rm cut}/P_{\rm gap}=0.918$. At $g=0$ the cut
was not measured, and the bound $P_{\rm cut}\le P_{\rm gap}$ limits the
probability to about $0.02$ or less ($0.0107$ in the first experiment and
$0.0202$ in the MPS calculation).

The bounds in Eq.~\eqref{eq:cutbounds35} are exact for ideal
probabilities. We estimate the four $Q_j$ by correcting the residual offset
on a reference string evolved at $J=0$ (Appendix~\ref{app:cut35}). The
contrast $\Delta_{\rm cut}$ of Eq.~\eqref{eq:cutcontrast35} remains positive
in all variants of the analysis
examined there. When the largest discrepancies observed on the control
circuits at the two couplings are subtracted, the lower end of its
statistical interval is $0.0456$. The contrast is not specific to the
smaller lattice or to the step size. The MPS calculation with the same
couplings on the 63-link lattice, where the cut crosses seven links, gives
$P_{\rm cut}=0.167$ at $g=2h$ and $0.030$ at $g=4h$, and at fixed $hT=1.05$
on 35 links it gives $\Delta_{\rm cut}=0.103$, $0.123$ and $0.128$ for four,
eight and sixteen steps (Appendix~\ref{app:sizes}).

\subsection{Measurement across a transverse cut}\label{app:cut35}

We acquired the data in this subsection separately from those in
Table~\ref{tab:joint35}. The cut in Fig.~\ref{fig:cut35} crosses links
$\mathcal C=\{71,82,93,104,115\}$, with $\ell=93$. For each
$j\ne\ell$ in this set,
\begin{equation}\label{eq:side35}
 Q_j=\tfrac14\avg{1+\Xt_\ell-\Xt_j-\Xt_\ell\Xt_j}.
\end{equation}
The seven local products retain their four reference preparations.
For the eight additional products we supplemented these with two
$J=0$ preparations. Starting from the straight string, we flipped
links $\{71,75,81,82,84,92,94,102,104,105,111,115\}$ in one preparation
and $\{84,93,102\}$ in the other. We fitted a gain and an offset
for each product at each coupling.

In a first measurement two checks on $L$ failed at $g=2h$.
We used these data to choose a reference subtraction for the
four side terms. Let $s_0$ denote the initial straight string evolved
at $J=0$, with the same $g$, $K$ and step size. Its charges are fixed,
but the plaquettes can change the flux. We therefore evaluated its
$Q_j$ exactly in the $2^{12}$-dimensional space generated by the
plaquette flips. For each state $s$ we used
\begin{equation}\label{eq:cutref35}
 Q_j^{\rm corr}(s)=Q_j^{\rm fit}(s)-Q_j^{\rm fit}(s_0)
                  + Q_j^{\rm exact}(s_0).
\end{equation}
This assumes that the residual additive error in $Q_j$ is common
to the two circuits. The local probability is unchanged. A second
measurement passed the tests on $L$ but missed the tolerance on
$P_{\rm gap}$ for hopping on the central link alone. We excluded
both data sets from the final estimates.

For the final measurement we retained the reference subtraction and
all tolerances. Eight preliminary blocks tested the calibration.
After these passed, we acquired a fixed set of 24 fresh blocks,
each containing all 13 settings at each of the two couplings.
Each setting had 64 randomizations of 256 shots per block, giving
393\,216 shots per setting in the final sample, or 10\,223\,616 shots in total.
We excluded the preliminary blocks from the estimates. The controls and
the uniform circuits used the same sequence of 656 controlled-$Z$
gates in 64 layers. All 15 gains and all 14 control tests passed
at both couplings in each stage.

Besides the four controls described above, we evolved the two
preparations of Fig.~\ref{fig:cut35}(b),(c) at $J=0$. To prepare
the bypass we flipped links $\{82,83,92,93,94,103\}$ of the straight
string. For the empty cut we flipped link 93 alone. The entire
statistical interval for $P_{\rm gap}$ had to lie within $0.05$
of the exact result on each added control. For $L$ the tolerances
were $0.05$ on the three hopping controls and $0.08$ on the three
controls with initial charges. We required a positive interval
for $L$ on the empty cut and for its excess over the bypass,
with the latter interval within $0.10$ of the exact difference.
At $g=2h$ the bypass gives $P_{\rm gap}=0.7761$ and $L=-0.0215$,
whereas the empty cut gives $0.9660$ and $0.8981$, respectively.

\begin{table}[t]
\caption{Independent four-step measurement on 35 links at
$hT=1.05$. The intervals are statistical. $C$ denotes the connected
correlation in Eq.~\eqref{eq:joint35cov}. The MPS uses $\chi=128$
and the same four steps.}\label{tab:cut35}
\centering\small
\setlength{\tabcolsep}{3.7pt}
\begin{tabular}{@{}ccrrr@{}}
\toprule
$g/h$ & Quantity & QPU & 95\% interval & MPS\\
\midrule
2 & $P_{\rm gap}$ & 0.1909 & $[0.1875,0.1944]$ & 0.1924\\
  & $C$ & 0.1103 & $[0.1085,0.1122]$ & 0.1118\\
  & $L$ & 0.1391 & $[0.1338,0.1448]$ & 0.1368\\
4 & $P_{\rm gap}$ & 0.0348 & $[0.0324,0.0371]$ & 0.0339\\
  & $C$ & 0.0306 & $[0.0285,0.0326]$ & 0.0311\\
  & $L$ & $-0.0051$ & $[-0.0094,-0.0006]$ & $-0.0088$\\
\bottomrule
\end{tabular}
\end{table}

The statistical intervals refer to the final sample conditional on
the control tests. They include no correction for repeated attempts.
In each of the three resampling procedures we repeated the fits and
the subtraction on every draw. We used the same block indices at the
two couplings. For the primary comparison we replaced a negative
$Q_j^{\rm corr}$ by zero before subtracting it, so that it could never
increase the lower estimate. All four central estimates were positive
at both couplings. For the calibration check we subtracted on each
draw the largest absolute deviation from the exact $L$ on the six
controls at $2h$ and the corresponding deviation in $P_{\rm gap}$ on
the four original controls at $4h$. For $L$ we took the larger
deviation with and without the replacement. The smallest of the three
lower endpoints was $0.0456$. As an additional check, including the
two extra controls also for $P_{\rm gap}$ gave $0.0265$.
These allowances test sensitivity to the errors seen on the controls.
Other errors in the uniform evolution may remain.

At $g=2h$, the four $Q_j$ on links $71$, $82$, $104$ and $115$
are $0.0101$, $0.0153$, $0.0187$ and $0.0078$, respectively.
The raw frequencies of the event in Eq.~\eqref{eq:cut35}
were $32\,938/393\,216$ at $2h$ and $13\,415/393\,216$ at $4h$.
On the straight string evolved at $J=0$, for which this event cannot
occur in the ideal circuit, the raw frequencies were $9\,141/393\,216$
and $8\,956/393\,216$, or $2.3\%$ at both couplings.
Table~\ref{tab:cut35} gives the mitigated bounds. A negative $L$
leaves zero as the physical lower bound. The agreement for
$P_{\rm gap}$ and $C$ need not extend to the separate factors. At $g=2h$ the measured $\avg{n_v n_w}=0.2598$
and $\avg{e_\ell}=0.3101$ differ from the MPS results $0.2694$ and
$0.2990$ by more than their statistical uncertainties.

To check the sensitivity of $\Delta_{\rm cut}$ to individual blocks,
we left out each of the 24 blocks in turn and repeated the fits.
The estimates ranged from $0.1030$ to $0.1057$. Analyzing the first
and last twelve blocks separately gave $0.1077$ and $0.1011$.
Omitting the subtraction in Eq.~\eqref{eq:cutref35} reduced the
estimate to $0.0661$, with a lower endpoint of $0.0108$ after the
corresponding control allowance. Finally, allowing separately for
the largest deviations in $P_{\rm gap}(2h)$, $\sum_j Q_j(2h)$
and $P_{\rm gap}(4h)$ on all six controls gave a lower endpoint
of $0.0010$. These additional checks were made after the measurement.

\subsection{Controls at six steps}\label{app:six}
We tested the same construction after six steps, at $hT=1.575$.
Eight blocks of 24 reference and control circuits, each with 40
randomizations of 256 shots, gave 1\,966\,080 shots. Four control
intervals at $g=2h$ and two at $g=4h$ extended outside their
tolerances. For instance, with hopping on the six neighboring links
alone at $2h$ we obtained $P_{\rm gap}=0.0466$ against $0.0126$
from exact evolution, with tolerance $0.02$. For the state in
Fig.~\ref{fig:cut35}(b) at $4h$ we obtained $0.6539$ against
$0.5924$, with tolerance $0.05$. We stopped at the controls. No
six-step measurement of the uniform evolution enters this work.

\section{Dependence on the lattice size and time step}\label{app:sizes}
We use a matrix product state~\cite{OstlundRommer1995,Schollwock2011,Orus2019}
to separate the effect of changing the lattice from that of changing
the couplings. We group the five qubits of each column on the
$5\times7$ block, or the seven qubits of each row on the $9\times7$
block, into a single MPS site. The stars and plaquettes act within a
site or between two neighboring sites. We sweep through the array in
alternate directions in successive steps, truncating the Schmidt
decomposition after each rotation between neighboring sites.

\begin{table*}[t]
\caption{Effect of the lattice size at fixed couplings in an MPS
calculation. We use $J/h=0.60$, $K/h=0.50$, $h\dt=0.2625$ and
$\chi=96$ on both lattices. The cut crosses five links on the 35-link
lattice and seven on the 63-link lattice. All entries are classical
results for the parameters of the 35-qubit experiment.}
\label{tab:sizes}
\centering
\begin{tabular*}{.89\textwidth}{@{\extracolsep{\fill}}ccrrrrrr@{}}
\toprule
 & & \multicolumn{3}{c}{Two steps, $hT=0.525$} &
 \multicolumn{3}{c}{Four steps, $hT=1.05$}\\
\cmidrule(lr){3-5}\cmidrule(lr){6-8}
$g/h$ & Links & $P_{\rm gap}$ & $P_{\rm cut}$ & $L$ &
 $P_{\rm gap}$ & $P_{\rm cut}$ & $L$\\
\midrule
2 & 35 & 0.06312 & 0.05558 & 0.01365 & 0.19239 & 0.17667 & 0.13678\\
  & 63 & 0.06312 & 0.05182 & 0.00126 & 0.19206 & 0.16742 & 0.11164\\
4 & 35 & 0.05353 & 0.05111 & 0.01177 & 0.03390 & 0.03174 & $-0.00876$\\
  & 63 & 0.05353 & 0.04936 & 0.00593 & 0.03388 & 0.03013 & $-0.01665$\\
\bottomrule
\end{tabular*}
\end{table*}

For each lattice we use the central link of the initial string and
draw the cut through its midpoint. We contract the diagonal projectors
in Eqs.~\eqref{eq:joint35} and~\eqref{eq:cut35} directly, keeping the
two star parities in the contraction until the last link of each
star is reached. We compute $L$ separately from the link and star
expectation values. After two steps $P_{\rm gap}$ agrees on the
two lattices to five decimal places at each coupling. After four
steps the difference at $2h$ is only $0.00034$
(Table~\ref{tab:sizes}). The effect on $P_{\rm cut}$ is larger. There are two
more links that have to be empty on the larger lattice. The sum in
Eq.~\eqref{eq:cutbounds35} also has two more terms.

Raising $\chi$ from 64 to 96 changes the entries in Table~\ref{tab:sizes}
by less than $2.6\times10^{-4}$. On 35 links the change from 96
to 128 is below $3.4\times10^{-7}$ for $P_{\rm gap}$ at the six
points of Table~\ref{tab:joint35} and below $7\times10^{-7}$ for
$P_{\rm cut}$ and $L$ at the two points of Table~\ref{tab:cut35}. Across the 41 couplings
of Fig.~\ref{fig:joint35} the absolute changes in $P_{\rm gap}$ and
$C$ from $\chi=64$ to $96$ are below $4\times 10^{-6}$ at both
times. These are checks of convergence with bond dimension.

At fixed $hT=1.05$, using four, eight and sixteen steps on 35 links
with $\chi=96$ gives $P_{\rm gap}=0.1924$, $0.2052$ and $0.2079$
at $g=2h$. For the same three step sizes we find
$\Delta_{\rm cut}=0.1029$, $0.1231$ and $0.1279$, and for the directly
computed probability $P_{\rm cut}=0.1767$, $0.1907$ and $0.1931$. With the
nominal step, $P_{\rm cut}$ is $0.0175$, $0.0556$, $0.1179$ and $0.1767$ after
one to four steps. Thus the
enhancement persists when the step size is reduced. The quantitative
comparison with the processor is for four steps.

\section{Scope and limitations of the measurements}\label{app:limits}
This appendix collects the limitations of the two experiments and of their
analysis.

\subsection{Mitigated local observables on 63 links}\label{app:limits63}
Neither the statistical nor the diagnostic envelope of
Sec.~\ref{sec:odr} bounds an unknown bias of the mitigation, and the
agreement between the two budgets of the Pauli propagation is a flag for the
stability of the reference and is not a proof of its convergence. The
deviations in Table~\ref{tab:accept} characterize the accepted channels only
and do not imply that the rejected ones could be recovered.

The mitigation has clear limits. Close to $39\%$ of the channels are
rejected, among them at least one star at every time point, so that neither
the total matter content of the lattice nor the average $\bar n_{\rm out}$
over the vertices away from the string can be reconstructed at any time, and
the total electric flux only at $T=0$. For 1,032 of the 1,129 rejected
channels the calibration fails the prediction test of the affine model,
whereas the gain is too weak for only 92. Among the accepted channels, 408
mitigated values lie outside the range $[-1,1]$ of a Pauli expectation
value, 94 of them together with their entire statistical envelope. They
occur where the ideal value is close to $\pm1$, so that an estimate that is
not constrained to the physical range scatters beyond it: for 381 of the
408 the reference exceeds $0.9$ in magnitude, and 106 occur at $T=0$, where
the ideal values are exactly $\pm1$. The median excess over the range is
$0.02$ (Fig.~\ref{fig:acceptmap}).

The flux is the observable for which the comparison with the reference is
least satisfactory. The lower panels of Fig.~\ref{fig:stringflux} show the
difference from PP80k. The statistical envelopes, with a median half width
of $0.004$, do not account for it: PP80k lies inside the statistical
envelope at only 10 of the 43 accepted time points. At $g=0$ and $g=0.5$
the mitigated flux exceeds the reference at intermediate times, by up to
$0.041$ and $0.045$, and at $g=0.5$ it falls below it by $0.041$ at the
final time. At $g=2$ and $g=4$ it lies below the reference from $T=0.45$
and $T=0.3$ onwards. At $g=2$ and $T=1.05$, the last accepted time point,
the mitigated flux of Eq.~\eqref{eq:fluxpoint} is to be compared with
$0.7425$ from PP20k, $0.7746$ from PP80k, $0.8332$ from the MPS and $0.8318$
from the PEPS. Both tensor-network estimates lie about $0.058$ above
PP80k and about $0.13$ above the mitigated flux, well outside its
statistical envelope. The two Pauli budgets differ by $0.032$ at this
point and fail the stability test from $T=0.6$ onwards for $g=2$ and from
$T=0.75$ onwards for $g=4$. The separate contributions of hardware noise
and mitigation bias to the flux discrepancy remain undetermined.
Where the reference is reliable, the deviations are nevertheless
significant. At $g=0$ the finite-$J$ reference tracks the exactly soluble
$J=0$ limit of Eq.~\eqref{eq:fluxg0}. At $g=4$ the mitigated flux lies below PP80k by
$0.011$ to $0.029$ between $T=0.3$ and $T=0.6$, where the two budgets agree
to within $0.002$. This indicates a residual bias of the mitigated
single-link observables of a few $10^{-2}$ in the occupation, in line with
the larger deviations of the link channels in Table~\ref{tab:accept}.

In summary, thirty-nine percent of the channels fail the acceptance
criteria, and most
of the rejected calibrations fail because the pooled affine response does
not describe them, not because their signal is too weak. As a consequence
no global quantity, such as the total matter content, can be reconstructed,
and the average over the string interior is missing at the latest times at
the resonance. The mitigated single-link observables retain a bias of a few
$10^{-2}$ relative to PP80k at points where the two truncation budgets
agree. At $g=2$ the two Pauli budgets separate at late times, and
the mitigated path flux at $T=1.05$ lies about $0.13$ below both
tensor-network estimates. The accessible time on 63 links, $T\simeq1.2$ in
units of $h^{-1}$, covers the onset of pair creation and of screening. The
probability $P_{\gamma_0}$ of the fully occupied path is available without
mitigation and without a classical reference only, and it does not allow us
to separate the motion and the breaking of the string from the effect of
noise. The 63-link data therefore do not by themselves establish that the
string breaks. That statement rests on the joint measurements on 35 links.

\subsection{Joint measurements on 35 links}\label{app:limits35}
The 35-qubit results refer to two times, $hT=0.525$ and $hT=1.05$, reached
in two and four steps of $h\dt=0.2625$, and the comparison with the classical
reference concerns this finite sequence of gates. With finer steps at the
same $hT$ the MPS values change, as quantified in
Appendix~\ref{app:sizes}. The controls at six steps did not pass their
tolerances (Appendix~\ref{app:six}), and no measurement of the uniform
evolution beyond $hT=1.05$ is reported. Whether the probability of
disconnection persists at later times, and whether the created charges move
apart, is not addressed by the present data.

The lower bound $L$ relies on the reference subtraction of
Eq.~\eqref{eq:cutref35}. This subtraction was chosen after a first cut
measurement had failed two checks. That measurement and a second one, which
missed a tolerance on $P_{\rm gap}$, are excluded. The quoted intervals are
conditional on the control tests of the final sample and include no
correction for repeated attempts. Without the subtraction
$\Delta_{\rm cut}$ is $0.0661$. The variants of the analysis listed in
Appendix~\ref{app:cut35} all leave $\Delta_{\rm cut}$ positive, and the
smallest lower endpoint among them is $0.0010$. These allowances test the
sensitivity to the errors seen on the controls. Other errors in the uniform
evolution may remain.

The statistical intervals do not cover every difference from the MPS
reference. At $g=0$ and $hT=1.05$ the measured $P_{\rm gap}=0.0107$ lies
below the MPS value $0.0202$, and at $g=2h$ the separate factors
$\avg{n_v n_w}$ and $\avg{e_\ell}$ differ from the MPS by more than their
statistical uncertainties, although $P_{\rm gap}$ and $C$ agree
(Appendix~\ref{app:joint35}).

The probability $P_{\rm cut}$ refers to a specified event, charges on $v$
and $w$ together with an empty cut through the central link. The upper bound
at $g=4h$ limits this event and not every disconnected configuration, and at
$g=0$ the cut was not measured. On the 63-link lattice the MPS calculation
with the same couplings gives a smaller lower bound, $L=0.112$ at $g=2h$,
because two more links enter the sum in Eq.~\eqref{eq:cutbounds35}, while the
directly computed $P_{\rm cut}$ is $0.167$ (Table~\ref{tab:sizes}). The
tests on other regions of the processor that preceded the choice of the
block are described in Appendix~\ref{app:joint35}.

\subsection{Classical simulability}\label{app:limitsclassical}
The local observables reported for 63 links are within reach of the
classical methods that served as references, and the MPS simulations of the
35-link circuits are converged in the bond dimension. We make no claim of a
computation beyond classical capabilities. For the benchmark of
Appendix~\ref{app:exact31} the lattice of 31 links is likewise well within
the reach of tensor-network methods~\cite{Magnifico2025}. On larger
two-dimensional lattices and at later times the growth of entanglement
limits matrix-product states, whose cost also depends on the path along
which the lattice is ordered~\cite{Scardicchio2026}. Projected
entangled-pair states are the natural ansatz in two
dimensions~\cite{VerstraeteCirac2004,Kelman2026}, but their exact
contraction is computationally hard~\cite{Schuch2007}.

\bibliography{Z2_Higgs_Paper2}
\end{document}